\documentclass[a4paper,11pt]{article}

\usepackage{jheppub}
\usepackage{bm,mathtools,booktabs,tabularx,slashed,braket,placeins}
\usepackage{lmodern}
\usepackage{microtype}
\usepackage{tikz}
\usetikzlibrary{decorations.markings,arrows.meta}
\allowdisplaybreaks[2]

\newcommand{\Lcrit}{L_{\rm crit}}
\newcommand{\lumunit}{\mathrm{erg\,s^{-1}}}
\newcommand{\gpair}{g_{h\phi\phi}}
\newcommand{\smix}{|\sin\theta|}
\newcommand{\bratio}{\mathcal B_{\rm inv}}
\newcommand{\dd}{\mathrm d}

\title{Supernova Constraints on Single and Double Scalar Production}
\author[a]{Huayang Song}
\affiliation[a]{Particle Theory and Cosmology Group, Center for Theoretical Physics of the Universe, Institute for Basic Science (IBS), Daejeon 34126, Republic of Korea}
\emailAdd{huayangs1990@ibs.re.kr}

\abstract{We study how the trilinear coupling $\gpair$ modifies the supernova cooling bound on the mixing angle $\theta$ between a light scalar $\phi$ and the Standard Model Higgs boson $h$. Since the leading contributions from the incoming and outgoing nucleons cancel, we revisit the nonrelativistic expansion of the single-scalar bremsstrahlung amplitude. Using a common power counting, we derive the amplitudes for $NN\to NN\phi$ and $NN\to NN\phi\phi$ in the one-pion-exchange approximation. We take the effective quartic self-coupling of $\phi$ to vanish at supernova energies and solve the Boltzmann equation for gravitationally bound and unbound scalars using the SFHo-18.8 profile. We find that, at a given scalar mass, $\gpair$ can either enhance or suppress the scalar luminosity depending on the mixing angle. For small mixing, double-scalar production can extend the excluded region to $\sin\theta=0$ even for values of $|\gpair|$ well below the upper bound from invisible Higgs decays. In the trapping regime, elastic scattering off nucleons enhances reabsorption and can shift the upper boundary to smaller values of $\smix$.}

\begin{document}

\maketitle

\section{Introduction}\label{sec:dark-intro}

The neutrino burst observed from SN~1987A provides important constraints on the interactions of light particles with the Standard Model (SM)~\cite{Kamiokande-II:1987idp,Bionta:1987qt,Raffelt:1987yt,Turner:1987by,Raffelt:1999tx,Fiorillo:2023frv}. In particular, a light CP-even scalar $\phi$ mixing with the SM Higgs boson $h$ can be produced in the supernova through nucleon bremsstrahlung, $NN\to NN\phi$. The energy carried away by the scalars can shorten the neutrino burst.

In most studies of the cooling bound, the couplings of $\phi$ to the SM particles are assumed to arise solely from Higgs mixing~\cite{Krnjaic:2015mbs,Dev:2020eam,Balaji:2022noj,Hardy:2024gwy,Joseph:2026nut,Yu:2026xtb}. For a given scalar mass $m_\phi$, the production, absorption and decay rates are then all proportional to $\sin^2\theta$ at leading order, where $\theta$ is the mixing angle between $h$ and $\phi$. The cooling bound can thus be evaded by taking a sufficiently small mixing angle.

In the SM extended by a real scalar singlet $S$, however, the two renormalizable interactions $SH^\dagger H$ and $S^2H^\dagger H$ with the Higgs doublet $H$ are independent~\cite{Barger:2007im}. After electroweak symmetry breaking, the latter gives rise to a trilinear interaction $h\phi^2$, whose coupling $\gpair$ can be sizable even for vanishing $\sin\theta$. For instance, imposing an unbroken $Z_2$ symmetry under which $S$ is odd forbids the mixing~\cite{Silveira:1985rk,McDonald:1993ex,Burgess:2000yq}, while the decay $h\to\phi\phi$ is still allowed for $2m_\phi<m_h$~\cite{Curtin:2013fra}. In the benchmark scenario BC4 of Ref.~\cite{Beacham:2019nyx}, the production of $\phi$ at accelerators is determined by the mixing~\cite{Clarke:2013aya,Winkler:2018qyg,Kling:2022uzy}, while in BC5 the decays $h\to\phi\phi$ and $B\to K\phi\phi$ can dominate for small $\sin\theta$~\cite{Boiarska:2019jym,Boiarska:2019vid}.

For single-scalar production, the authors of Ref.~\cite{Dev:2020eam} derived the cooling bound in the one-pion-exchange (OPE) approximation. The effects of realistic temperature and density profiles on production, reabsorption and decay were studied in Ref.~\cite{Balaji:2022noj}. More recently, the authors of Ref.~\cite{Joseph:2026nut} reconsidered the nonrelativistic expansion of the bremsstrahlung amplitude. For small $m_\phi$, resonant production through mixing with the longitudinal plasmon can also be important~\cite{Hardy:2016kme,Hardy:2024gwy}. Additional constraints on $\sin\theta$ can be obtained from energy deposition in the stellar envelope and from the positrons and photons produced in scalar decays~\cite{Joseph:2026nut,Yu:2026xtb}.

The effect of double-scalar production on supernova cooling has received less attention. For a scalar coupled quadratically to nucleons, the energy loss through $NN\to NN\phi\phi$ was estimated in Ref.~\cite{Olive:2007aj} and subsequently studied in the context of ultralight scalar dark matter~\cite{Stadnik:2015kia,Stadnik:2020bfk,Sibiryakov:2020eir}. In the $Z_2$-symmetric Higgs portal model, the authors of Ref.~\cite{Bauer:2020nld} used this estimate and considered trapping through $\phi N\to\phi N$. Double-scalar bremsstrahlung was also calculated in the soft radiation approximation in Ref.~\cite{Cox:2024oeb}, where the coupling of a scalar pair to nucleons arises at one loop from its interaction with photons.

Pair production is also possible for a light pseudoscalar $a$. In this case, CP conservation forbids $aH^\dagger H$ but allows $a^2H^\dagger H$~\cite{Bauer:2017ota}. Thus, even if $a$ does not couple to the nucleon axial current, the Higgs portal interaction can induce $NN\to NNaa$. The axial coupling, on the other hand, gives rise to $NN\to NNa$~\cite{Carenza:2019pxu,Lella:2023bfb}.

In this work, we study how $\gpair$ modifies the cooling bound on $\sin\theta$, treating the two as independent parameters. For sufficiently small $\smix$, $NN\to NN\phi\phi$ can dominate over $NN\to NN\phi$ despite the additional phase-space suppression. If double-scalar production alone gives a luminosity above the cooling limit, the exclusion extends to $\sin\theta=0$. On the other hand, the same interaction induces $\phi N\to\phi N$. A scalar produced through mixing can scatter several times before escaping and is thus more likely to be reabsorbed through $NN\phi\to NN$. Consequently, $\gpair$ can also affect the cooling bound for larger $m_\phi$, where double-scalar production is suppressed.

Since the linear and quadratic interactions of $\phi$ involve the same hadronic operator, we first revisit the nonrelativistic expansion of the amplitude for $NN\to NN\phi$. The leading contributions from the incoming and outgoing nucleons cancel~\cite{Dev:2020eam,Dev:2021kje,Balaji:2022noj,Joseph:2026nut}. To determine the first nonvanishing contribution, we expand the spinor numerators and the nucleon and pion propagators using a common power counting. We then obtain the amplitude for $NN\to NN\phi\phi$ by evaluating the same hadronic matrix element at the total four-momentum of the scalar pair.

To calculate the absorption rate of a scalar through $NN\phi\phi\to NN$, one needs the distribution of the second scalar. In $NN\to NN\phi\phi$, one scalar can escape even if the other is gravitationally bound. Scattering off a nucleon can also transfer a scalar from a bound to an unbound state and vice versa. For a fixed supernova profile, we thus solve the stationary Boltzmann equation for both bound and unbound scalars, allowing for the decay of a bound scalar before it returns to the star. For $m_\phi=10\,\mathrm{MeV}$ and $\sin\theta=0$, we find that the cooling bound can probe an invisible Higgs branching ratio as small as $3\times10^{-4}$.

The paper is organized as follows. In Sec.~\ref{sec:dark-model}, we introduce the scalar interactions and estimate the relative importance of single- and double-scalar production. We derive the corresponding amplitudes in Secs.~\ref{sec:SN-single} and~\ref{sec:dark-double}, respectively. In Sec.~\ref{sec:dark-transport}, we discuss the calculation of the scalar luminosity. We present the cooling constraints in Sec.~\ref{sec:dark-results} and conclude in Sec.~\ref{sec:dark-conclusions}. Some details of the calculations are given in the appendices.

\section{Higgs portal interactions and hadronic matching}\label{sec:dark-model}

\subsection{Scalar singlet extension of the SM}
We consider the SM extended by a real scalar singlet $S$. The most general renormalizable Lagrangian involving $S$ is given by
\begin{align}
    \mathcal L\supset\frac12\partial_\mu S\partial^\mu S-\frac12 m_S^2S^2-V_{\rm self}(S)-\mu_{HS}SH^\dagger H-\frac{\lambda_{HS}}{2}S^2 H^\dagger H,
\end{align}
where $H$ is the SM Higgs doublet and $V_{\rm self}$ contains the linear, cubic and quartic terms in $S$. After electroweak symmetry breaking, the singlet can mix with the SM Higgs boson. The quartic portal interaction also contributes to the singlet mass and generates a trilinear coupling of the Higgs boson to two singlets.

We work in the mass eigenstate basis with the physical light scalar $\phi$ and the SM-like Higgs boson $h$. For small mixing, we take $\cos\theta\simeq1$ and write the relevant interactions as
\begin{align}
    \mathcal L\supset\frac12\partial_\mu\phi\partial^\mu\phi-\frac1 2m_\phi^2\phi^2-(h+\sin\theta\,\phi)\sum_f\frac{m_f}{v}\bar f f-\frac{g_{h\phi\phi}}2h\phi^2+\cdots,\label{eq:dark-portal}
\end{align}
where $v\simeq246\,\mathrm{GeV}$ and the sum runs over the SM fermions. We take $m_\phi$, $\sin\theta$ and $\gpair$ as independent parameters. To see this, let us shift $S$ such that $\braket{S}=0$. The off-diagonal element of the scalar mass matrix is then $\mu_{HS}v$, while $\gpair=\lambda_{HS}v$ in the limit of vanishing mixing. In particular, an unbroken $Z_2$ symmetry under which $S$ is odd forbids the mixing but allows the $h\phi^2$ interaction.

We set the cubic self-coupling of $\phi$ to zero. Otherwise, for nonzero mixing, $NN\to NN\phi^*\to NN\phi\phi$ also contributes. For $\mathcal L\supset-\lambda_\phi\phi^4/4!$, the effective quartic coupling at energies well below $m_h$ is given at tree level by
\begin{align*}
 \lambda_{\rm eff}=\lambda_\phi-\frac{3g_{h\phi\phi}^2}{m_h^2}\,,
\end{align*}
where the second term arises from $h$ exchange in the $s$, $t$ and $u$ channels. To study the effect of $\gpair$ on the cooling bound, we set the renormalized $\lambda_{\rm eff}$ to zero at supernova energies. At tree level, this amounts to taking $\lambda_\phi=3g_{h\phi\phi}^2/m_h^2$ for each value of $\gpair$. This cancellation requires fine tuning and is not enforced by the $Z_2$ symmetry.

For $2m_\phi<m_h$, the Higgs decay channel $h\to\phi\phi$ is kinematically allowed, with a partial width
\begin{align}
    \Gamma(h\to\phi\phi)=\frac{g_{h\phi\phi}^2}{32\pi m_h}\sqrt{1-\frac{4m_\phi^2}{m_h^2}}.\label{eq:dark-higgs-invisible-width}
\end{align}
The bound on invisible Higgs decays still allows a sizable trilinear coupling. Assuming that both scalars escape the detector and that $h\to\phi\phi$ is the only nonstandard Higgs decay, we obtain, for $m_\phi\ll m_h/2$,
\begin{align}
 |\gpair|<\left(32\pi m_h\Gamma_h^{\rm SM}
 \frac{\bratio^{\rm max}}{1-\bratio^{\rm max}}\right)^{1/2}
 \simeq2.48\,\mathrm{GeV},
 \label{eq:invisible}
\end{align}
where we have used $m_h=125\,\mathrm{GeV}$, $\Gamma_h^{\rm SM}=4.07\,\mathrm{MeV}$~\cite{ParticleDataGroup:2024cfk} and the ATLAS upper bound on the invisible branching ratio $\bratio^{\rm max}=0.107$ at $95\%$ confidence level~\cite{ATLAS:2023tkt}. This corresponds to $|\lambda_{HS}|\lesssim 1.0\times10^{-2}$ in the limit of vanishing mixing. For comparison, the projected sensitivity of $2.6\%$ at the HL-LHC~\cite{Heinemann:2019trx} corresponds to $|\gpair|\simeq1.17\,\mathrm{GeV}$. The projected statistical sensitivity of about $0.05\%$ at the CEPC~\cite{CEPCStudyGroup:2025kmw} would probe $|\gpair|\simeq0.16\,\mathrm{GeV}$.

\subsection{Effective interactions with nucleons and pions}

At energies well below the Higgs mass, we integrate out $h$ at tree level. Combining the resulting quadratic interaction with the linear one induced by the mixing, we obtain

\begin{align}
    \mathcal L_{\rm eff}\supset-\frac{\mathcal J_\phi}{v}\sum_fm_f\bar f f+\cdots,\qquad \mathcal J_\phi\equiv\sin\theta\,\phi-\frac{g_{h\phi\phi}}{2m_h^2}\phi^2.\label{eq:dark-universal-source}
\end{align}

At leading order in $\alpha_s$, integrating out the heavy quarks $Q=c,b,t$ gives $m_Q\bar Q Q\to-\alpha_s G^a_{\mu\nu}G^{a\mu\nu}/(12\pi)$~\cite{Shifman:1978zn}. For three light flavors, the resulting QCD scalar operator can be expressed in terms of the trace of the energy--momentum tensor,
\begin{align}
    \mathcal L_{\rm eff}^{\rm QCD}&=-\frac{\mathcal J_\phi}{v}\mathcal O_h+\cdots,\nonumber\\
    \mathcal O_h&\equiv\sum_{q=u,d,s}m_q\bar q q-\frac{\alpha_s}{4\pi}G^a_{\mu\nu}G^{a\mu\nu}
    =\frac29\Theta^\mu_{\ \mu}+\frac79\sum_{q=u,d,s}m_q\bar q q,\label{eq:dark-QCD-trace-source}
\end{align}
where $\Theta^\mu_{\ \mu}$ is the trace of the QCD energy--momentum tensor. The effective interactions with leptons remain as given in Eq.~\eqref{eq:dark-universal-source}, while the QCD scalar operator $\mathcal O_h$ determines the corresponding hadronic interactions~\cite{Winkler:2018qyg,Dev:2020eam}.

For a nucleon $N$, we define the scalar form factors by $\braket{N|m_q\bar q q|N}=m_N f_{Tq}^{(N)}\bar u_N u_N$ at zero momentum transfer. The SM-like Higgs coupling to the nucleon is then given by~\cite{Hoferichter:2017olk}
\begin{align}
    \braket{N|\mathcal O_h|N}&=m_N f_N\bar u_N u_N, & f_N&=\frac29+\frac79\sum_{q=u,d,s}f_{Tq}^{(N)}, & y_{hNN}&=\frac{m_Nf_N}{v}.\label{eq:dark-higgs-nucleon-source}
\end{align}
For pions, the leading chiral realization in the isospin limit gives $\Theta^\mu_{\ \mu}\to-\partial_\mu\pi^a\partial^\mu\pi^a+2m_\pi^2\pi^a\pi^a$ and $\sum_{q=u,d,s}m_q\bar q q\to m_\pi^2\pi^a\pi^a/2$, where we have kept only terms quadratic in the pion fields~\cite{Donoghue:1990xh,Winkler:2018qyg,Dev:2020eam}. Substituting these expressions into Eq.~\eqref{eq:dark-QCD-trace-source}, we obtain the effective hadronic interactions
\begin{align}
    \mathcal L_{\rm had}=-y_{hNN}\mathcal J_\phi\bar NN+\frac{\mathcal J_\phi}{v}\left[\frac29\partial_\mu\pi^a\partial^\mu\pi^a-\frac56 m_\pi^2\pi^a\pi^a\right]+\cdots.\label{eq:dark-hadronic-master}
\end{align}

\subsection{Relative importance of single- and double-scalar production}\label{sec:relative}

To see when double-scalar production becomes important, let us compare the emissivities of $NN\to NN\phi$ and $NN\to NN\phi\phi$. From Eq.~\eqref{eq:dark-QCD-trace-source}, the corresponding amplitudes are given by
\begin{align}
 \mathcal M_\phi&=\frac{\sin\theta}{v}\mathcal A_{\rm had}(k_\phi),&
 \mathcal M_{\phi\phi}^{\rm loc}&=-\frac{\gpair}{vm_h^2}\mathcal A_{\rm had}(K),
 \label{eq:dark-production-amplitude-scaling}
\end{align}
where $\mathcal A_{\rm had}$ denotes the hadronic matrix element of $-\mathcal O_h$ and $K=k_1+k_2$ is the total four-momentum of the scalar pair. The superscript $\mathrm{loc}$ denotes a single insertion of the quadratic interaction in Eq.~\eqref{eq:dark-universal-source}. The same hadronic matrix element is evaluated at $k_\phi^2=m_\phi^2$ and $s=K^2\geq4m_\phi^2$, respectively.

We denote by $\mathcal I(s)$ the energy-weighted phase-space integral of the spin-summed $|\mathcal A_{\rm had}|^2$ for emission of a state of mass $\sqrt{s}$. In the absence of an ambient scalar population, we obtain
\begin{align}
 Q_\phi&=\frac{\sin^2\theta}{v^2}\mathcal I(m_\phi^2),\nonumber\\
 Q_{\phi\phi}^{\rm loc}&=\frac{\gpair^2}{32\pi^2v^2m_h^4}
 \int_{4m_\phi^2}^\infty\dd s\,\sqrt{1-\frac{4m_\phi^2}{s}}\,\mathcal I(s),
 \label{eq:dark-production-emissivity-scaling}
\end{align}
where $\mathcal I(s)$ includes the initial nucleon distributions and, in general, the Pauli blocking factors of the final nucleons. The factor $1/(32\pi^2)$ follows from $\dd\Phi_4=\dd\Phi_3\,\dd s\,\dd\Phi_2/(2\pi)$ after integrating over the two-body phase space of the pair and including the symmetry factor $1/2!$.

For $m_\phi\ll T$, the energy $K^0$ of the pair is typically of order $T$. Since $s\leq(K^0)^2$, the additional integration over $s$ gives a factor of order $T^2$. We thus have
\begin{align}
 \frac{Q_{\phi\phi}^{\rm loc}}{Q_\phi}
 &=\frac{\gpair^2 T^2}{32\pi^2m_h^4\sin^2\theta}\mathcal F \nonumber\\
 &\simeq1.17\,\mathcal F\left(\frac{|\gpair|}{1\,\mathrm{GeV}}\right)^2
 \left(\frac{10^{-7}}{\smix}\right)^2
 \left(\frac{T}{30\,\mathrm{MeV}}\right)^2,
 \label{eq:dark-production-rate-ratio}
\end{align}
where
\begin{align}
 \mathcal F=\int_{4m_\phi^2}^\infty\frac{\dd s}{T^2}\sqrt{1-\frac{4m_\phi^2}{s}}\,
 \frac{\mathcal I(s)}{\mathcal I(m_\phi^2)}.
 \label{eq:phase-integral}
\end{align}
For $m_\phi=10\,\mathrm{MeV}$ and $T=30\,\mathrm{MeV}$, using the amplitudes derived below and the Maxwell--Boltzmann distributions in Eq.~\eqref{eq:per-spin} with a proton fraction $Y_p=0.50$ and the nuclear inputs of Sec.~\ref{sec:collisions}, we obtain $\mathcal F\simeq8.8$. Thus, for $|\gpair|=1\,\mathrm{GeV}$, well below the bound in Eq.~\eqref{eq:invisible}, the two emissivities are comparable already at $\smix\simeq3.2\times10^{-7}$. In Sec.~\ref{sec:fixedg} we show how even smaller values of $|\gpair|$ can appreciably modify the lower boundary of the cooling constraint.

\section{Single-scalar production in nucleon bremsstrahlung}\label{sec:SN-single}

For a CP-even scalar, the leading contributions from the incoming and outgoing nucleons cancel~\cite{Ishizuka:1989ts,Arndt:2002yg,Dev:2020eam,Dev:2021kje,Balaji:2022noj,Joseph:2026nut}. After this cancellation, the terms due to the shift of the pion momentum can be of the same order as those proportional to $m_\phi^2$ in the nucleon propagators. We therefore expand the spinor numerators and the nucleon and pion propagators using a common power counting in the tree-level OPE approximation~\cite{Friman:1979ecl,Brinkmann:1988vi}.

We consider scalar emission in nucleon scattering,
\begin{equation}
    N(p_1)N(p_2)\longrightarrow N(p_3)N(p_4)\phi(k_\phi),
    \label{eq:SN-single-process}
\end{equation}
where $k_\phi^\mu=(E_\phi,\bm k_\phi)$ and $k_\phi^2=m_\phi^2$.

\begin{figure}[!t]
\centering
\begin{tikzpicture}[x=1cm,y=1cm,line width=.58pt,font=\small,
  fermion/.style={postaction={decorate},decoration={markings,mark=at position .53 with {\arrow{Stealth[length=3.2pt,width=3.1pt]}}}},
  pion/.style={densely dotted,line width=.85pt},scalar/.style={dashed},
  dot/.style={circle,inner sep=1.1pt,fill=black}]
  \foreach \j/\lab in {0/a,1/b,2/c,3/d,4/e}{
    \begin{scope}[xshift=\j*2.85cm]
      \foreach \y in {0,1.03}{
        \draw[fermion] (-1.08,\y)--(0,\y);
        \draw[fermion] (0,\y)--(1.08,\y);
      }
      \draw[pion] (0,0)--(0,1.03);
      \node[dot] at (0,0) {};
      \node[dot] at (0,1.03) {};
      \ifnum\j=4
        \node[left,inner sep=2pt] at (0,.77) {$q$};
        \node[left,inner sep=2pt] at (0,.25) {$k$};
        \draw[scalar] (0,.515)--(.87,.515) node[right,inner sep=1pt] {$\phi$};
        \node[dot] at (0,.515) {};
      \else
        \ifodd\j\def\dy{-1}\def\yy{0}\def\mom{q}\else\def\dy{1}\def\yy{1.03}\def\mom{k}\fi
        \ifnum\j<2 \def\dx{1}\else\def\dx{-1}\fi
        \node[left,inner sep=2pt] at (0,.515) {$\mom$};
        \draw[scalar] (.32*\dx,\yy)--(.88*\dx,{\yy+.53*\dy}) node[inner sep=1.4pt,anchor=center,xshift=\dx*6pt] {$\phi$};
        \node[dot] at (.32*\dx,\yy) {};
      \fi
      \node at (0,-.99) {(\lab)};
    \end{scope}
  }
\end{tikzpicture}
\caption{Direct-channel diagrams for $NN\to NN\phi$ in the one-pion-exchange approximation. The solid, dotted and dashed lines denote the nucleon, pion and light scalar, respectively. The exchange diagrams are obtained by interchanging the final-state nucleons. Replacing the external scalar at each vertex by a pair of scalars gives the diagrams for double-scalar production induced by $h\phi^2$.}
\label{fig:ope}
\end{figure}
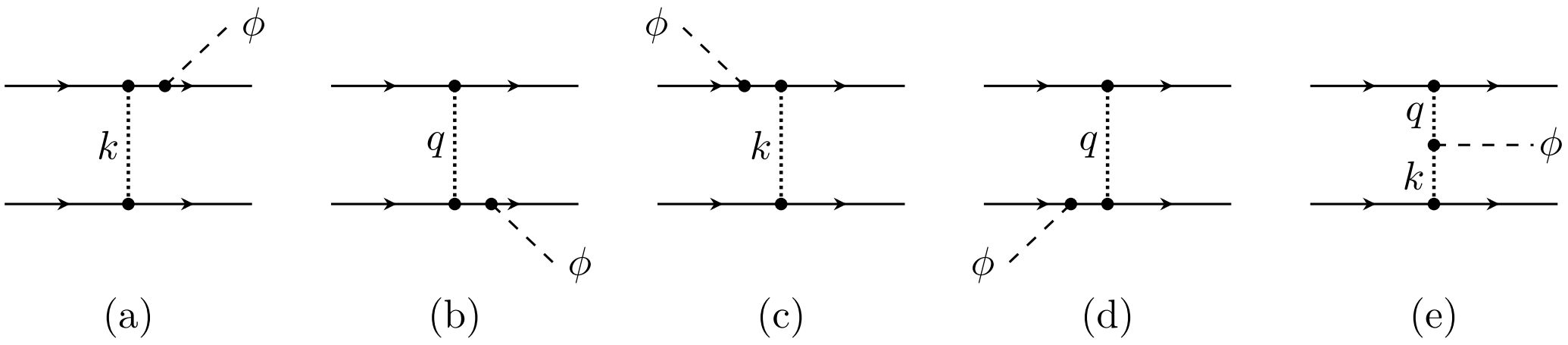

\subsection{Relativistic amplitude and power counting}

At hadronic scales, the interactions relevant for single-scalar bremsstrahlung are parameterized by
\begin{align}
    \mathcal L_{\rm int}^{(1)} ={}&+g_{pp\pi}\bar N i\gamma_5\tau^a\pi^aN -g_{\phi NN}\phi\bar NN \nonumber\\
      &+\frac{\phi}{2}\left[ c_d^{(1)}\partial_\mu\pi^a\partial^\mu\pi^a -c_m^{(1)}m_\pi^2\pi^a\pi^a\right].
    \label{eq:SN-linear-interactions}
\end{align}
From Eq.~\eqref{eq:dark-hadronic-master} we obtain
\begin{align}
g_{\phi NN}&=y_{hNN}\sin\theta, & c_d^{(1)}&=\frac{4\sin\theta}{9v}, & c_m^{(1)}&=\frac{5\sin\theta}{3v}.
\label{eq:SN-linear-matching}
\end{align}

We take $N=(p,n)^T$ and $g_{pp\pi}=2m_N f_{pp}/m_\pi$, where $f_{pp}$ is the pseudovector pion--nucleon coupling. For the direct and exchange diagrams, we define
\begin{align}
    k^\mu&=p_2^\mu-p_4^\mu,& l^\mu&=p_2^\mu-p_3^\mu,& D_k&=\bm k^2+m_\pi^2,& D_l&=\bm l^2+m_\pi^2.
    \label{eq:SN-single-kinematics}
\end{align}
We further define $q=k-k_\phi=p_3-p_1$ and use the standard $i\mathcal M$ convention, with pion and nucleon propagators $i/(r^2-m_\pi^2+i0)$ and $i(\slashed p+m_N)/(p^2-m_N^2+i0)$, respectively. For the five direct-channel diagrams in Fig.~\ref{fig:ope}, we obtain
\begin{align}
 \mathcal M_a&=+\frac{g_{pp\pi}^2g_{\phi NN}}{k^2-m_\pi^2} \frac{(\bar u_4\gamma_5u_2) \bar u_3(\slashed p_3+\slashed k_\phi+m_N)\gamma_5u_1} {(p_3+k_\phi)^2-m_N^2},\nonumber\\
 \mathcal M_b&=+\frac{g_{pp\pi}^2g_{\phi NN}}{q^2-m_\pi^2} \frac{\bar u_4(\slashed p_4+\slashed k_\phi+m_N)\gamma_5u_2 (\bar u_3\gamma_5u_1)}{(p_4+k_\phi)^2-m_N^2},\nonumber\\
 \mathcal M_c&=+\frac{g_{pp\pi}^2g_{\phi NN}}{k^2-m_\pi^2} \frac{(\bar u_4\gamma_5u_2) \bar u_3\gamma_5(\slashed p_1-\slashed k_\phi+m_N)u_1} {(p_1-k_\phi)^2-m_N^2},\nonumber\\
 \mathcal M_d&=+\frac{g_{pp\pi}^2g_{\phi NN}}{q^2-m_\pi^2} \frac{\bar u_4\gamma_5(\slashed p_2-\slashed k_\phi+m_N)u_2 (\bar u_3\gamma_5u_1)}{(p_2-k_\phi)^2-m_N^2},\nonumber\\
 \mathcal M_e&=-g_{pp\pi}^2 \frac{\mathcal A_1(k,q) (\bar u_4\gamma_5u_2)(\bar u_3\gamma_5u_1)} {(k^2-m_\pi^2)(q^2-m_\pi^2)},
 \label{eq:SN-relativistic-amplitudes}
\end{align}
where $u_i=u(p_i)$ and
\begin{equation}
 \mathcal A_1(k,q) =c_d^{(1)}k\cdot q-c_m^{(1)}m_\pi^2.
 \label{eq:SN-single-pion-vertex}
\end{equation}

The relative sign in Eq.~\eqref{eq:SN-relativistic-amplitudes} follows from the vertices $-ig_{\phi NN}$ and $+i\delta^{ab}\mathcal A_1(k,q)$, with $k$ entering and $q$ leaving the pion vertex. The exchange amplitude is obtained by interchanging the two final-state nucleons and including the Fermi sign.

Since the scalar energy is of the order of the nucleon kinetic energy, we adopt the power counting
\begin{align}
 |\bm p_i|\sim|\bm k|\sim|\bm l|\sim m_\pi\sim Q, &\qquad \epsilon\equiv\frac{Q}{m_N}\ll1,\nonumber\\
 E_\phi\sim|\bm k_\phi| &\sim\frac{Q^2}{m_N}=\epsilon Q.
 \label{eq:SN-single-power}
\end{align}
We count $m_\phi\lesssim E_\phi$ and $k^0,l^0\sim Q^2/m_N$. Thus a shift of the spatial pion momentum by $\bm k_\phi$ is of relative order $\epsilon$, whereas $m_\phi^2/(m_NE_\phi)$ is at most of order $\epsilon^2$.

\subsection{Cancellation among the nucleon contributions}

Using the Dirac equations and denoting the spinor numerators in Fig.~\ref{fig:ope} by $N_a,\ldots,N_d$, we obtain
\begin{align}
 N_a=N_c&=-\frac{1}{2m_N} (\bar u_4\slashed k\gamma_5u_2) (\bar u_3\slashed k\gamma_5u_1),\nonumber\\
 N_b=N_d&=-\frac{1}{2m_N} (\bar u_4\slashed q\gamma_5u_2) (\bar u_3\slashed q\gamma_5u_1),
 \label{eq:SN-numerator-pairs}
\end{align}
where we have used $q=k-k_\phi$. With $\bar u u=2m_N$ and $\chi^\dagger\chi=1$, the leading terms are $-2m_N\mathcal O_k$ and $-2m_N\mathcal O_{k-k_\phi}$, respectively, where
\begin{align}
 \mathcal O_k&=(\chi_4^\dagger\bm\sigma\cdot\bm k\chi_2)
               (\chi_3^\dagger\bm\sigma\cdot\bm k\chi_1),\nonumber\\
 \mathcal O_{k k_\phi}&=(\chi_4^\dagger\bm\sigma\cdot\bm k_\phi\chi_2)
               (\chi_3^\dagger\bm\sigma\cdot\bm k\chi_1)
               +(\bm k\leftrightarrow\bm k_\phi).
 \label{eq:SN-spin-operators}
\end{align}
In particular, $\mathcal O_{k-k_\phi}=\mathcal O_k-\mathcal O_{k k_\phi}+\mathcal O(\epsilon^2Q^2)$. The equality of the numerators within each pair allows us to combine the propagators before expanding in $\epsilon$.

Writing $G_i^{(\pm)}=[(p_i\pm k_\phi)^2-m_N^2]^{-1}$, we define
\begin{align}
 \mathcal G_{ac}&\equiv2m_NE_\phi(G_3^{(+)}+G_1^{(-)}),& \mathcal G_{bd}&\equiv2m_NE_\phi(G_4^{(+)}+G_2^{(-)}).
 \label{eq:SN-propagator-pairs}
\end{align}
With $\mathcal H_k=\mathcal O_k/D_k$ and $\mathcal H_{k-k_\phi}=\mathcal O_{k-k_\phi}/[(\bm k-\bm k_\phi)^2+m_\pi^2]$, the nucleon contribution to the required order is
\begin{align}
 \mathcal M_{N,t} &=+\frac{g_{pp\pi}^2g_{\phi NN}}{E_\phi} \left[(\mathcal G_{ac}+\mathcal G_{bd})\mathcal H_k +\mathcal G_{bd}(\mathcal H_{k-k_\phi}-\mathcal H_k) \right].
 \label{eq:SN-nucleon-paired}
\end{align}

To determine which terms survive, we expand
\begin{align}
 G_i^{(\pm)}=\frac{\pm1}{2m_NE_\phi}
 \left[1+\alpha_i+\alpha_i^2-\frac{\bm p_i^2}{2m_N^2}
 \mp\frac{m_\phi^2}{2m_NE_\phi}+\mathcal O(\epsilon^3)\right],
 \qquad \alpha_i=\frac{\bm p_i\cdot\bm k_\phi}{m_NE_\phi}.
 \label{eq:SN-nucleon-propagators}
\end{align}
The zeroth-order terms cancel separately in $\mathcal G_{ac}$ and $\mathcal G_{bd}$. At first order, momentum conservation gives $\mathcal G_{ac}^{(1)}=-\mathcal G_{bd}^{(1)}=x_k/(m_NE_\phi)$, where $x_k=\bm k\cdot\bm k_\phi$. The sum $\mathcal G_{ac}+\mathcal G_{bd}$ thus starts at order $\epsilon^2$. The second term in Eq.~\eqref{eq:SN-nucleon-paired} is of the same order since
\begin{align}
 \delta\mathcal H_k^{(1)}
 \equiv(\mathcal H_{k-k_\phi}-\mathcal H_k)^{(1)}
 =\frac1{D_k}\left(-\mathcal O_{k k_\phi}+\frac{2x_k}{D_k}\mathcal O_k\right).
 \label{eq:SN-OPE-shift}
\end{align}
The two terms in Eq.~\eqref{eq:SN-OPE-shift} come from the numerator and the pion propagator, respectively. Corrections of relative order $\epsilon^2$ to the spinors and the static pion propagators multiply the vanishing zeroth-order propagator sums.

To calculate the remaining contribution, we define
\begin{equation}
 \mathcal R_\phi\equiv \sum_{i=1,2}(\bm p_i\cdot\bm k_\phi)^2 -\sum_{i=3,4}(\bm p_i\cdot\bm k_\phi)^2.
 \label{eq:SN-single-recoil}
\end{equation}
Energy conservation through the required order, together with $\bm k_\phi^2=E_\phi^2-m_\phi^2$, gives
\begin{align}
 (\mathcal G_{ac}+\mathcal G_{bd})^{(2)} &=-\frac{\bm k_\phi^2}{m_NE_\phi} +\frac{E_\phi}{m_N}-\frac{2m_\phi^2}{m_NE_\phi} -\frac{\mathcal R_\phi}{m_N^2E_\phi^2} \nonumber\\
 &=-\frac{m_\phi^2}{m_NE_\phi} -\frac{\mathcal R_\phi}{m_N^2E_\phi^2}.
 \label{eq:SN-second-order-pairs}
\end{align}
The first nonvanishing nucleon-emission amplitude is therefore
\begin{align}
 \mathcal M_{N,t}^{\phi,\rm lead} &=+\frac{g_{pp\pi}^2g_{\phi NN}}{E_\phi} \left[(\mathcal G_{ac}+\mathcal G_{bd})^{(2)}\mathcal H_k +\mathcal G_{bd}^{(1)}\delta\mathcal H_k^{(1)}\right] \nonumber\\
 &=-\frac{g_{pp\pi}^2}{D_k} \left[\mathcal T_k^{(1)}\mathcal O_k +\mathcal B_k^{(1)}\mathcal O_{k k_\phi}\right],
 \label{eq:SN-single-nucleon}
\end{align}
where
\begin{align}
 \mathcal T_k^{(1)} &=\frac{g_{\phi NN}}{E_\phi}\left[ \frac{m_\phi^2}{m_NE_\phi} +\frac{\mathcal R_\phi}{m_N^2E_\phi^2} +\frac{2x_k^2}{m_NE_{\phi}D_k}\right],\nonumber\\
 \mathcal B_k^{(1)} &=-\frac{g_{\phi NN}x_k}{m_NE_\phi^2}.
 \label{eq:SN-single-TB}
\end{align}

We can now compare the mass-dependent contribution with previous results. Keeping only the explicit $m_\phi^2$ terms in Eq.~\eqref{eq:SN-nucleon-propagators} gives $-2m_\phi^2/(m_NE_\phi)$ in the propagator sum. The first two terms in Eq.~\eqref{eq:SN-second-order-pairs} cancel half of this contribution. The remaining term agrees with Eq.~(E.22) of Ref.~\cite{Dev:2021kje} and accounts for the factors $1/4$, $1$ and $1/2$ multiplying the nucleon, pion and interference contributions, respectively, in Eq.~(A.3) of Ref.~\cite{Balaji:2022noj} relative to Eq.~(2.12) of Ref.~\cite{Dev:2020eam}. In the counting of Eq.~\eqref{eq:SN-single-power}, the recoil term proportional to $\mathcal R_\phi$ and both terms from $\delta\mathcal H_k^{(1)}$ have to be kept as well.

\subsection{Emission from the exchanged pion and the spin sum}

For emission from the exchanged pion, the two pseudoscalar bilinears give a factor of order $Q^2$, the two pion propagators give $Q^{-4}$ and the scalar vertex is of order $Q^2\sin\theta/v$. At leading order we obtain
\begin{align}
 \mathcal M_{\pi,t}^{\phi,\rm lead}=\frac{g_{pp\pi}^2\mathcal A_{1,k}^{(0)}}{D_k^2}\mathcal O_k,\qquad
 \mathcal A_{1,k}^{(0)}=-c_d^{(1)}\bm k^2-c_m^{(1)}m_\pi^2 .
 \label{eq:SN-single-pion}
\end{align}
For nucleon emission, the factor $g_{\phi NN}/E_\phi\sim f_N\sin\theta/(v\epsilon^2)$ compensates the $\epsilon^2$ suppression in Eq.~\eqref{eq:SN-nucleon-paired}. Thus, both amplitudes contribute at order $g_{pp\pi}^2\sin\theta/v$. In the nucleon amplitude, $\mathcal B_k^{(1)}/\mathcal T_k^{(1)}\sim1/\epsilon$ compensates the relative suppression of $\mathcal O_{k k_\phi}$.

Combining the two contributions, we obtain
\begin{align}
 \mathcal M_t^{\phi,\rm lead}&=-\frac{g_{pp\pi}^2}{D_k}
 \left(\mathcal F_k^{(1)}\mathcal O_k+\mathcal B_k^{(1)}\mathcal O_{k k_\phi}\right),\qquad
 \mathcal F_k^{(1)}=\mathcal T_k^{(1)}-\frac{\mathcal A_{1,k}^{(0)}}{D_k}.
 \label{eq:SN-single-Mt}
\end{align}
The exchange amplitude is $\mathcal M_u^{\phi,\rm lead}=-\mathcal M_t^{\phi,\rm lead}|_{3\leftrightarrow4}$. Hence, the $pp$ and $nn$ amplitudes are $\mathcal M_t+\mathcal M_u$, while the $np$ amplitude is $-\mathcal M_t+2\mathcal M_u$. For $\bm k_\phi=0$, $\mathcal F_k^{(1)}=g_{\phi NN}/m_N-\mathcal A_{1,k}^{(0)}/D_k$, and the nucleon and pion contributions interfere constructively. Their relative sign in this limit differs from that in Eq.~(A.14) of Ref.~\cite{Joseph:2026nut}. For nonzero $\bm k_\phi$, we also obtain the mixed spin structure $\mathcal O_{k k_\phi}$ in addition to the shift of the pion propagator included in that reference.

For convenience, we introduce the real symmetric matrix
\begin{align}
 U_k^{ab}=\frac{\mathcal F_k^{(1)} k^a k^b+
 \mathcal B_k^{(1)}(k^a k_\phi^b+k_\phi^a k^b)}{D_k},\qquad
 U_l^{ab}=U_k^{ab}|_{3\leftrightarrow4},
 \label{eq:spin-tensor}
\end{align}
where $a,b$ are spatial indices. Using the trace of four Pauli matrices, we obtain
\begin{align}
 \mathcal W_k=\mathrm{tr}(U_k^2),\qquad \mathcal W_l=\mathrm{tr}(U_l^2),\qquad
 \mathcal W_{kl}=\mathrm{tr}(U_k)\mathrm{tr}(U_l)-2\mathrm{tr}(U_kU_l).
 \label{eq:SN-W-terms}
\end{align}
The leading, unaveraged spin sums are then
\begin{align}
 \sum_{\rm spins}|\mathcal M_{pp}^{\phi,\rm lead}|^2 &=4g_{pp\pi}^4(\mathcal W_k+\mathcal W_l+\mathcal W_{kl}), \nonumber\\
 \sum_{\rm spins}|\mathcal M_{np}^{\phi,\rm lead}|^2 &=4g_{pp\pi}^4(\mathcal W_k+4\mathcal W_l-2\mathcal W_{kl}).
 \label{eq:SN-single-spin-summed}
\end{align}
The $nn$ expression follows by isospin symmetry. Averaging over the initial spins gives an additional factor of $1/4$. The symmetry factors for identical nucleons enter the phase-space integral in Appendix~\ref{app:numerics}.

The power counting in Eq.~\eqref{eq:SN-single-power} applies to the OPE diagrams in Fig.~\ref{fig:ope} and the corresponding exchange diagrams. A systematic chiral expansion of the nuclear scalar current also involves short-distance interactions~\cite{Hoferichter:2015ipa}. In Appendix~\ref{app:spin}, we compare our result with previous calculations and check the expansion of the relativistic amplitude.

\section{Double-scalar production}\label{sec:dark-double}

\subsection{Nucleon bremsstrahlung}

We now consider $NN\to NN\phi(k_1)\phi(k_2)$ induced by $\gpair$. From Eq.~\eqref{eq:dark-hadronic-master}, we obtain the quadratic interactions
\begin{align}
\mathcal L_{\rm int}^{(2)}&=-\frac{C_N}{2}\phi^2\bar NN+\frac{\phi^2}{4}\left[c_d^{(2)}\partial_\mu\pi^a\partial^\mu\pi^a-c_m^{(2)}m_\pi^2\pi^a\pi^a\right],\nonumber\\
C_N&=-\frac{y_{hNN}g_{h\phi\phi}}{m_h^2},\qquad c_d^{(2)}=-\frac{4g_{h\phi\phi}}{9vm_h^2},\qquad c_m^{(2)}=-\frac{5g_{h\phi\phi}}{3vm_h^2}.
\label{eq:dark-double-hadronic-matching}
\end{align}
The $\phi\phi NN$ and $\phi\phi\pi^a\pi^b$ vertices are $-iC_N$ and $i\delta^{ab}\mathcal A_2(k,q)$, respectively, where $\mathcal A_2(k,q)$ is given by Eq.~\eqref{eq:SN-single-pion-vertex} with $c_{d,m}^{(1)}\to c_{d,m}^{(2)}$. In particular, the factor $1/2!$ in the quadratic scalar source is canceled by the two contractions of the scalar fields.

Since the two scalars are emitted from the same vertex, only their total four-momentum enters the hadronic matrix element. Defining $K=k_1+k_2$, $\Omega=K^0$ and $s=K^2$, we obtain the amplitude and its spin sum from Sec.~\ref{sec:SN-single} by the replacements
\begin{align}
 (k_\phi,E_\phi,m_\phi^2)&\longrightarrow(K,\Omega,s),&
 (g_{\phi NN},c_d^{(1)},c_m^{(1)})&\longrightarrow(C_N,c_d^{(2)},c_m^{(2)}).
 \label{eq:pair-map}
\end{align}
For instance, the two coefficients in Eq.~\eqref{eq:SN-single-TB} are now given by
\begin{align}
 \mathcal T_k^{(2)}&=\frac{C_N}{\Omega}\left[
 \frac{s}{m_N\Omega}+\frac{\mathcal R_K}{m_N^2\Omega^2}
 +\frac{2(\bm k\cdot\bm K)^2}{m_N\Omega D_k}\right],&
 \mathcal B_k^{(2)}&=-\frac{C_N\,\bm k\cdot\bm K}{m_N\Omega^2},
 \label{eq:dark-double-TB}
\end{align}
where $\mathcal R_K$ is obtained from Eq.~\eqref{eq:SN-single-recoil} by replacing $\bm k_\phi$ with $\bm K$. As in the single-scalar case, the terms of order $C_N/\Omega$ cancel. In the power counting of Eq.~\eqref{eq:SN-single-power}, the contributions from the nucleons and the exchanged pion are thus both of order $g_{pp\pi}^2\gpair/(vm_h^2)$.

The difference between single- and double-scalar production is particularly simple for $m_\phi\to0$. In this limit, we have $s=2E_{\phi,1}E_{\phi,2}(1-\cos\vartheta_{12})$, where $\vartheta_{12}$ is the angle between the two emitted scalars. Thus, the first term in $\mathcal T_k^{(2)}$ survives for noncollinear emission, while the corresponding term in $\mathcal T_k^{(1)}$ vanishes.

The replacements $m_\phi\to\sqrt{s}$ and $E_\phi\to\Omega$ were also used in Eq.~(A15) of Ref.~\cite{Cox:2024oeb}, following the soft radiation approximation of Ref.~\cite{Hardy:2024gwy}. To compare with their result for $np\to np\phi\phi$, we keep only the first term in $\mathcal T_k^{(2)}$ and the corresponding term in the exchange amplitude. For this comparison only, we evaluate the remaining $np\to np$ amplitude in elastic kinematics. Denoting the sum of the two contributions by $\mathcal M_s$, we obtain
\begin{align}
 \sum_{\rm spins}|\mathcal M_s|^2
 &=\frac{C_N^2}{m_N^2}\frac{s^2}{\Omega^4}
 \sum_{\rm spins}|\mathcal M_{np\to np}|^2
 =256\pi^2\frac{C_N^2}{m_N^2}\frac{s^2}{\Omega^4}
 E_{\rm cm}^2\frac{\dd\sigma_{np}}{\dd\Omega_{\rm cm}},
\end{align}
where $E_{\rm cm}$ is the center-of-mass energy of the two nucleons and $\dd\sigma_{np}/\dd\Omega_{\rm cm}$ is the unpolarized differential cross section for $np\to np$. As in Sec.~\ref{sec:SN-single}, we sum over the four initial spin states.

Using Eq.~(19) of Ref.~\cite{Cox:2024oeb} to identify $g_{\chi N}^2=C_N^2$ and taking $m_{34}^2=s$ and $E_{34}=\Omega$, we find a coefficient of $1024\pi^2$ in Eq.~(A15) of that reference, as also follows from Eqs.~(3.22) and~(3.23) of Ref.~\cite{Hardy:2024gwy}. The origin of this difference can be seen directly from Eq.~\eqref{eq:SN-second-order-pairs}. Keeping only the explicit $s$ terms in the nucleon propagators gives $-2s/(m_N\Omega)$ in the propagator sum. However, the first two terms in Eq.~\eqref{eq:SN-second-order-pairs} give $\Omega/m_N-\bm K^2/(m_N\Omega)=s/(m_N\Omega)$, leaving $-s/(m_N\Omega)$.\footnote{For $\bm K=0$ in the initial $NN$ center-of-mass frame, we denote the energy of each initial and final nucleon by $E_i$ and $E_f$, respectively. Substituting $2(E_i-E_f)=\Omega$ into Eq.~\eqref{eq:SN-propagator-pairs}, we obtain $\mathcal G_{ac}+\mathcal G_{bd}=-m_N\Omega/(E_iE_f)$ before expanding in $1/m_N$.}

For this contribution, our amplitude is thus smaller by a factor of two and the squared amplitude by a factor of four. This difference applies only to the term proportional to $s^2/\Omega^4$ and is independent of the symmetry factor $1/2!$ in the pair phase space. For the emissivity, we include all terms in Eq.~\eqref{eq:dark-double-TB}, emission from the exchanged pion and its interference with nucleon emission.

\subsection{Additional amplitudes from the quadratic interactions}

\paragraph{Scattering off two nucleons.}
Crossing one scalar in $NN\to NN\phi\phi$ gives $NN\phi(k_\phi)\to NN\phi(k'_\phi)$ with $K=k'_\phi-k_\phi$. While $K^2\geq4m_\phi^2$ for pair production, we have $K^2\leq0$ for scattering. In particular, one can have $K^0=0$ for $\bm K\ne0$, so that the expansion in $\bm p_i\cdot\bm K/(m_N K^0)$ used to derive Eq.~\eqref{eq:dark-double-TB} breaks down. We thus apply crossing to Eq.~\eqref{eq:SN-relativistic-amplitudes} before the nonrelativistic expansion.

As in Eq.~\eqref{eq:SN-numerator-pairs}, the two diagrams on the same nucleon line have a common numerator. For the line connecting nucleons 1 and 3, the sum of the two propagator factors is
\begin{align}
 P_{31}&=\frac{2m_N}{(p_3+K)^2-m_N^2+i0}
         +\frac{2m_N}{(p_1-K)^2-m_N^2+i0}.
 \label{eq:crossed-propagators}
\end{align}
For either intermediate momentum $r=p_3+K$ or $p_1-K$, we have
\begin{align}
 \frac{2m_N}{r^2-m_N^2+i0}
 =\frac{m_N}{E_{\bm r}}\left(\frac{1}{r^0-E_{\bm r}+i0}
                     -\frac{1}{r^0+E_{\bm r}-i0}\right),
 \qquad E_{\bm r}=\sqrt{m_N^2+\bm r^2}.
 \label{eq:crossed-poles}
\end{align}
Since $r^0$ and $E_{\bm r}$ are both $m_N+\mathcal O(Q^2/m_N)$, the intermediate nucleon can be on shell only at $r^0=E_{\bm r}$. The second term, corresponding to the antinucleon pole at $r^0=-E_{\bm r}$, is regular in the kinematic region of interest,
\begin{align}
 -\frac{m_N}{E_{\bm r}(r^0+E_{\bm r})}
 =-\frac{1}{2m_N}+\mathcal O\!\left(\frac{Q^2}{m_N^3}\right).
 \label{eq:regular}
\end{align}
The two diagrams on each nucleon line thus give a total of $-1/m_N$ from the negative-energy poles.

For the positive-energy pole, we use
\begin{align*}
 \frac{1}{r^0-E_{\bm r}+i0}=
 {\rm PV}\frac{1}{r^0-E_{\bm r}}-i\pi\delta(r^0-E_{\bm r}).
\end{align*}
The $\delta$ function corresponds to an on-shell nucleon between $NN\to NN$ and $\phi N\to\phi N$, in either order. Since we take the nucleons to be in local equilibrium and include $\phi N\to\phi N$ in the transport equation, these successive collisions should not be counted again. Dropping the $\delta$ function from the amplitude still leaves a singular principal value. Subtracting the contribution of successive collisions from the rate therefore requires a separate prescription~\cite{Ala-Mattinen:2023rbm}.

To see the importance of the principal value away from the poles, let us take $\bm p_{1,2}=\pm\bm p$ and $\bm p_{3,4}=-\bm K/2\pm\bm p'$, with both $\bm p$ and $\bm p'$ perpendicular to $\bm K$. Energy conservation gives $E_3=E_1-\Omega/2$, where $\Omega=K^0$. For $|\Omega|\sim|\bm K|\sim Q^2/m_N$, we then have
\begin{align}
 P_{31}=2m_N\left(\frac{1}{2E_1\Omega}+\frac{1}{K^2-2E_1\Omega}\right)
 =-\frac{K^2}{2m_N\Omega^2}+\mathcal O\!\left(\frac{\epsilon^2}{m_N}\right).
 \label{eq:crossed-example}
\end{align}
For $|\bm K|=2|\Omega|$, we obtain $P_{31}\simeq3/(2m_N)$. Since the two negative-energy poles together give $-1/m_N$, the principal values give $5/(2m_N)$ and thus contribute at the same order. This expansion is in general invalid for $\Omega\to0$.

For the comparison in Sec.~\ref{sec:inputs}, we replace $P_{31}$ and the analogous $P_{42}$ by $-1/m_N$ and include the coupling to the exchanged pion, neglecting the pion energies in the amplitude. We refer to the sum of the negative-energy pole terms and the pion contribution in this approximation as the static contribution. We keep the spatial momentum transfers and the nucleon kinetic energies in the phase-space integral. For the direct diagrams, we obtain

\begin{align}
 \mathcal M_{t}^{\rm stat}&=
 \frac{g_{pp\pi}^2\gpair}{m_h^2}
 (\chi_3^\dagger\sigma^a\chi_1)\,\mathcal T_{ab}\,
 (\chi_4^\dagger\sigma^b\chi_2),\nonumber\\
 \mathcal T_{ab}&=
 \frac{y_{hNN}}{m_N}\left(\frac{k_a k_b}{D_k}+\frac{q_a q_b}{D_q}\right)
 +\frac{4\bm k\cdot\bm q/9+5m_\pi^2/3}{vD_kD_q}\,q_a k_b,
 \label{eq:current-static}
\end{align}
where $\bm q=\bm k-\bm K$, $D_q=\bm q^2+m_\pi^2$ and $a,b$ are spatial indices. The exchange amplitude is obtained by interchanging the final-state nucleons as in Sec.~\ref{sec:SN-single}. Away from the poles and for $|\Omega|\sim|\bm K|\sim Q^2/m_N$, we recover the leading amplitude including the principal values by replacing $1/m_N$ in the first and second nucleon terms by $-P_{31}$ and $-P_{42}$, respectively, where $P_{42}$ is obtained from $P_{31}$ by interchanging the nucleon lines.

\paragraph{Elastic scalar--nucleon scattering.}
For $\phi(k)N(p)\to\phi(k')N(p')$, we obtain from Eq.~\eqref{eq:dark-double-hadronic-matching}
\begin{equation}
\mathcal M_{\phi N\to\phi N}^{\rm contact}=-C_N\bar u(p')u(p)
=-2m_NC_N\left[\chi^{\prime\dagger}\chi+\mathcal O\!\left(\frac{Q^2}{m_N^2}\right)\right].
\label{eq:dark-double-contact-scattering}
\end{equation}
At leading order the scattering is isotropic in the center-of-mass frame, so that $\sigma_{\phi N}^{\rm tr}=\sigma_{\phi N}=C_N^2/(4\pi)$. To calculate the energy transfer, we use the same amplitude and retain the nucleon kinetic energies in the energy-conserving $\delta$ function. We obtain
\begin{align}
\nu=E-E'=\frac{\bm p\cdot\bm Q_t}{m_N}+\frac{\bm Q_t^2}{2m_N},
\qquad \bm Q_t=\bm k-\bm k',
 \label{eq:recoil}
\end{align}
where $E$ and $E'$ are the initial and final scalar energies, respectively. For $Q_t\equiv|\bm Q_t|\sim E\sim Q^2/m_N$, we have $\nu/E\sim\epsilon$ from thermal motion and $\nu/E\sim\epsilon^2$ from recoil for a nucleon initially at rest. In the stellar medium, the energy transfer thus depends on the scattering angle even for a momentum-independent amplitude. We discuss the effect of this angular dependence in Sec.~\ref{sec:inputs}.

\paragraph{Pions and leptons.}
In the absence of thermal pions we neglect $\pi^-p\to n\phi\phi$. For the analogous process with a pair of Dirac fermions, see Ref.~\cite{Newstead:2026vjq}. We retain virtual pion exchange and $\phi\to\pi\pi$ above threshold. In deriving the bounds we neglect scattering off leptons, $\phi\phi\to\pi\pi$, $\ell^+\ell^-\leftrightarrow\phi\phi$ and $\gamma\gamma\leftrightarrow\phi\phi$~\cite{Olive:2007aj,Cox:2024oeb}. We estimate the effects of the muon and pion channels in Sec.~\ref{sec:inputs}.

\section{Scalar emission from a supernova}\label{sec:dark-transport}

\subsection{Cooling criterion and supernova profile}\label{sec:criterion}

To derive the cooling bound, we calculate the net energy carried by scalars per unit time across a sphere of radius $R_f$. Following Refs.~\cite{Raffelt:1999tx,Chang:2016ntp,Joseph:2026nut}, we adopt the conventional cooling criterion at $1\,\mathrm{s}$ after bounce,
\begin{align}
 L_\phi^\infty(R_f)\leq\Lcrit,\qquad \Lcrit=3\times10^{52}\,\lumunit,\qquad R_f=100\,\mathrm{km},
 \label{eq:criterion}
\end{align}
where $L_\phi^\infty(R_f)$ denotes the net outward scalar luminosity at $R_f$, with energy and time measured at infinity. For the SFHo-18.8 model, the neutrino luminosity at this time is $4.4\times10^{52}\,\lumunit$~\cite{Joseph:2026nut}. We discuss the effect of taking this value for $\Lcrit$ in Sec.~\ref{sec:inputs}. Deriving a confidence limit from the observed neutrino events would further require the time evolution of the neutrino signal~\cite{Fiorillo:2023frv}.

For $\gpair=0$, one can integrate the local emission rate along each ray with the corresponding attenuation factor~\cite{Dev:2020eam,Balaji:2022noj,Caputo:2022rca}. For $\gpair\ne0$, however, the rate for $NN\phi\phi\to NN$ depends on the occupation number of the second scalar. In the free-streaming limit, this occupation number can be much smaller than its equilibrium value, as is also the case for pair-produced dark fermions~\cite{DeRocco:2019jti,Cerdeno:2026rgq}. We thus determine the distribution of $\phi$ and its absorption rate self-consistently.

\begin{figure}[!htbp]
\centering
\includegraphics[width=.96\linewidth]{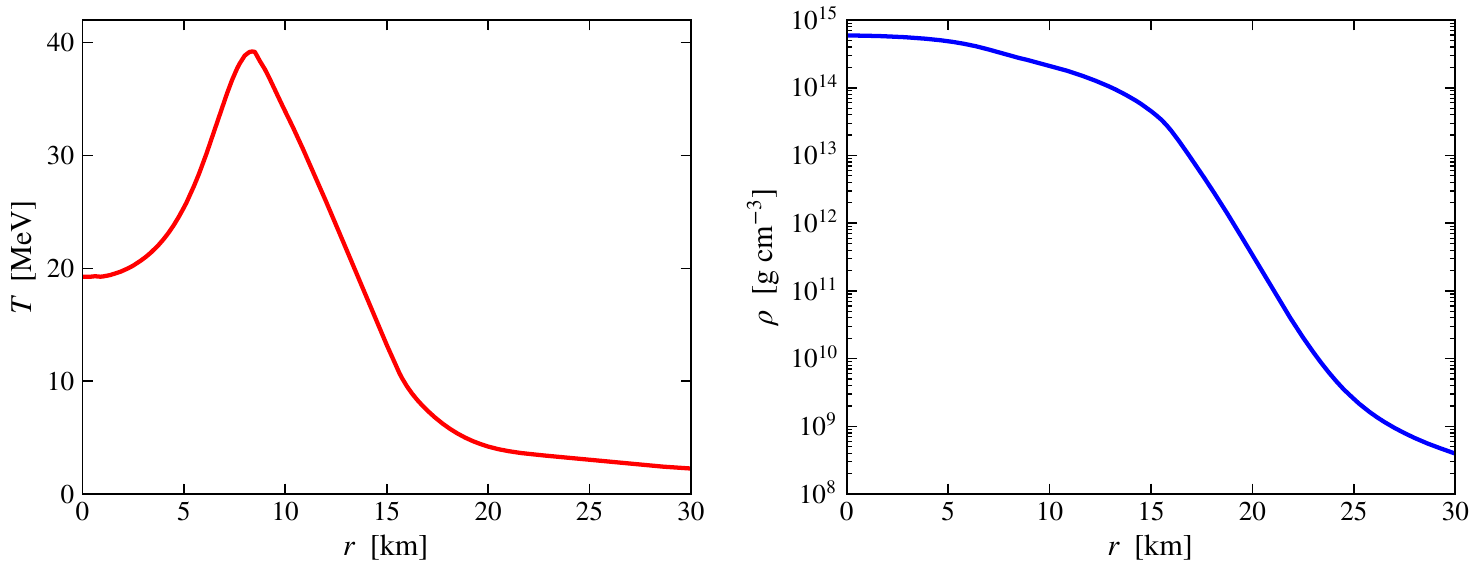}
\caption{Temperature (left) and mass density (right) as functions of the radius for the SFHo-18.8 model at $1\,\mathrm{s}$ after bounce, as given in Fig.~2 of Ref.~\cite{Joseph:2026nut}. The temperature reaches its maximum of about $39\,\mathrm{MeV}$ at $r\simeq8.4\,\mathrm{km}$ and decreases to $2.3\,\mathrm{MeV}$ at $R_c=30\,\mathrm{km}$.}
\label{fig:profile}
\end{figure}

For the temperature $T(r)$ and mass density $\rho(r)$, we adopt the SFHo-18.8 supernova profile shown in Fig.~\ref{fig:profile}.\footnote{See the \href{https://wwwmpa.mpa-garching.mpg.de/ccsnarchive/}{Garching Core-Collapse Supernova Archive} for the underlying simulations.} We take the baryon number density to be $n_B=\rho/m_u$, where $m_u$ is the atomic mass unit, and fix $Y_p=n_p/n_B=0.50$ throughout the star. We include interactions with the medium up to $R_c=30\,\mathrm{km}$ and only vacuum decays for $r>R_c$.

To include the effect of gravity, we consider a static and spherically symmetric metric,
\begin{align}
 \dd s^2=\alpha^2(r)\dd t^2-X^2(r)\dd r^2-r^2\dd\Omega^2,\qquad E_\infty=\alpha(r)E,
 \label{eq:geometry}
\end{align}
where $E$ is the energy measured by a local static observer and $E_\infty$ is the conserved energy along a geodesic. For a scalar escaping to infinity, $E_\infty$ is its energy there. From the density profile we obtain $\alpha(0)\simeq0.74$ and $\alpha(R_c)\simeq0.93$ as discussed in Appendix~\ref{app:gravity}. We denote by $\mathcal U$ and $\mathcal B$ the states with $E_\infty\geq m_\phi$ and $E_\infty<m_\phi$, respectively. The corresponding local momenta are separated by $p_{\rm esc}=m_\phi\sqrt{\alpha^{-2}-1}$.

For $NN\to NN\phi\phi$, one scalar can escape to infinity even if the other is gravitationally bound. The latter can participate in the inverse reaction or gain enough energy through $\phi N\to\phi N$ to escape. Furthermore, a bound scalar can cross the sphere at $R_f$. In this case, one also has to take into account the energy carried back into the star.

\subsection{Transport equation}\label{sec:collisions}

We discretize the scalar energy at infinity into groups labeled by $E_{\infty,i}$. The distribution in the $i$th group is denoted by $f_i(r,\mu)$, where $\mu$ is the cosine of the angle between the scalar momentum and the outward radial direction. Following the treatment of neutrino transport in spherical symmetry~\cite{Bruenn:1985en,Schinder:1989,Burrows:2000xsm,Rampp:2002bq,Thompson:2002mw,Mezzacappa:2020oyq}, we write the stationary Boltzmann equation along a trajectory as
\begin{equation}
 v_i\frac{\dd f_i}{\dd\ell}=C_i[f],
 \label{eq:transport-all}
\end{equation}
where $\ell$ is the distance measured by a local static observer, $v_i=p_i/E_i$, $E_i=E_{\infty,i}/\alpha(r)$ and $p_i=\sqrt{E_i^2-m_\phi^2}$. The collision term $C_i$ is defined per unit local time. The derivative is taken at fixed $E_{\infty,i}$ and angular momentum $l=rp_i\sqrt{1-\mu^2}$. For later use, we define
\begin{align*}
 J_i^{(n)}(r)=\frac12\int_{-1}^1\dd\mu\,P_n(\mu) f_i(r,\mu),\qquad
 J_i=J_i^{(0)},\qquad H_i=J_i^{(1)},
\end{align*}
where $P_n$ are the Legendre polynomials. The number density and radial number flux in the $i$th group are $w_i J_i$ and $w_i v_i H_i$, respectively, where $w_i=p_i E_i\Delta E_i/(2\pi^2)$ and $\Delta E_i$ is the quadrature weight in the local energy.

Defining $h_i=e^{-E_i/T}$, we write the collision term as
\begin{align}
 w_i C_i={}&a_i\left[h_i(1+f_i)-f_i\right]-a_i^\pi f_i\nonumber\\
 &+\sum_j b_{ij}\left[h_i h_j(1+f_i)(1+J_j)-f_i J_j\right]\nonumber\\
 &+\sum_j\left[(1+f_i)\mathcal S_{ji}[f_j]-f_i\mathcal S_{ij}[1+f_j]\right],
 \label{eq:dark-pair-gain-loss}
\end{align}
where the first line describes single-scalar production and absorption. The coefficient $a_i$ includes $NN\phi\to NN$ and the decays of $\phi$ into $e^+e^-$, $\mu^+\mu^-$ and $\gamma\gamma$. The corresponding production rates are obtained by detailed balance. Since we assume no thermal pions, we include $\phi\to\pi\pi$ above threshold only in the loss term, denoted by $a_i^\pi$.

In the second line of Eq.~\eqref{eq:dark-pair-gain-loss}, we average the kernel for $NN\leftrightarrow NN\phi\phi$ over the relative angle of the two scalars, and denote the resulting symmetric kernel by $b_{ij}$. The distribution of the second scalar then enters only through $J_j$. Since either of the two scalars can be in the $i$th group, the factor $1/2!$ in the reaction rate cancels in the equation for $f_i$. In the absence of an ambient scalar population, the pair emissivity is
\begin{align}
 Q_{\phi\phi}^{\rm loc}=\frac12\sum_{ij}(E_i+E_j)b_{ij}h_i h_j
 =\sum_{ij}E_i b_{ij}h_i h_j .
 \label{eq:tagged}
\end{align}
For unrestricted scalar phase space, this reproduces Eq.~\eqref{eq:dark-production-emissivity-scaling}. The emissivity into unbound states alone is
\begin{align}
 Q_{\phi\phi}^{\mathcal U}
   =\sum_{i\in\mathcal U}\sum_{j\in\mathcal U\cup\mathcal B} E_i b_{ij}h_i h_j\,.
 \label{eq:tagged-U}
\end{align}
For a pair with one bound scalar, only the energy of the unbound one enters this sum. Since the latter is already specified, no additional factor of $1/2$ is needed.

The last line of Eq.~\eqref{eq:dark-pair-gain-loss} describes scattering. At given initial and final scalar energies $E_i$ and $E_j$, the energy transfer $\nu=E_i-E_j$ is fixed, whereas the momentum transfer $Q_t$ depends on the scattering angle $\vartheta$. By Eq.~\eqref{eq:recoil}, different angles thus probe different nucleon momenta even for an angle-independent $\phi N\to\phi N$ amplitude. Integrating over the azimuthal angle, we obtain~\cite{Bruenn:1985en,Thompson:2002mw}
\begin{align}
 \mathcal S_{ij}[f_j](\mu)
 &=\sum_{n=0}^{n_{\max}}(2n+1)S_{ij}^{(n)}P_n(\mu)J_j^{(n)},\qquad
 \mathcal S_{ij}[1]=S_{ij}^{(0)}\equiv S_{ij}.
 \label{eq:elastic-angular}
\end{align}
For scattering off individual nucleons we take $n_{\max}=4$. The angular average alone corresponds to $n_{\max}=0$, for which $\mathcal S_{ij}[f_j]=S_{ij}J_j$. We compare the two results in Sec.~\ref{sec:inputs}.

For a free nucleon with initial and final four-momenta $p$ and $p'$, we have $(p-p')^2\leq0$. Thus, $\phi N\to\phi N$ is allowed, while $N\to N\phi$ and $N\to N\phi\phi$ are forbidden. In a dilute gas at fixed $T$ and $Y_p$, the scattering rate per scalar starts at order $n_B$, whereas the first nonvanishing contributions to both bremsstrahlung emissivities are of order $n_B^2$. Keeping the leading term in the density expansion of each rate, we take $S_{ij}=S_{ij}^N$ for $\phi N\to\phi N$, including the energy transfer in Eq.~\eqref{eq:recoil}, and retain $NN\leftrightarrow NN\phi$ and $NN\leftrightarrow NN\phi\phi$.

Scattering off two nucleons first contributes at order $n_B^2$. As shown in Sec.~\ref{sec:dark-double}, the principal value and the static term can contribute at the same order in $Q/m_N$. We therefore omit the entire two-nucleon scattering contribution from our reference calculation. A consistent calculation would require the response of the interacting medium to the sum of the one- and two-nucleon scalar currents, including their interference. For the analogous density response in neutrino scattering, see Ref.~\cite{Bedaque:2018wns}. The density expansion need not be reliable in the central region. In Sec.~\ref{sec:inputs} we include only the static term in Eq.~\eqref{eq:current-static} for comparison.

Detailed balance gives $h_i S_{ij}^{(n)}=h_j S_{ji}^{(n)}$ for each $n$. The last line of Eq.~\eqref{eq:dark-pair-gain-loss} thus vanishes for a Bose--Einstein distribution at the local temperature even for a nonzero chemical potential. Pair production and absorption in the second line further require a vanishing chemical potential in equilibrium.

At the order considered, $a_i,a_i^\pi\propto\sin^2\theta$ and $b_{ij},S_{ij}\propto\gpair^2$. The collision kernels are given in Appendix~\ref{app:numerics}.

Unless otherwise specified, we neglect Pauli blocking of the final-state nucleons and take the Maxwell--Boltzmann distribution for each initial spin state~\cite{Dev:2020eam,Joseph:2026nut},
\begin{equation}
 f_a^N(\bm p)=\frac{n_a}{2}\left(\frac{2\pi}{m_NT}\right)^{3/2}
 e^{-\bm p^2/(2m_NT)},\qquad
 2\int\frac{\dd^3\bm p}{(2\pi)^3}f_a^N(\bm p)=n_a,
 \label{eq:per-spin}
\end{equation}
where $a=p,n$, $n_p=Y_p n_B$ and $n_n=(1-Y_p)n_B$. We take $m_N=938.918\,\mathrm{MeV}$, $m_\pi=135\,\mathrm{MeV}$ for the exchanged pion, $f_{pp}=1$, $v=246\,\mathrm{GeV}$ and $m_h=125\,\mathrm{GeV}$. For comparison with previous calculations of single-scalar production, we take $y_{hNN}=1.71\times10^{-3}$, corresponding to $f_N\simeq0.45$ in Eq.~\eqref{eq:dark-higgs-nucleon-source}. We use the same value for double-scalar production and scattering. In Sec.~\ref{sec:inputs} we also use $f_N=0.31$, following the one-nucleon result $0.307(18)$ of Ref.~\cite{Hoferichter:2017olk}.

We require regularity at the center. For $i\in\mathcal U$, there is no incoming flux at $R_c$, i.e., $f_i(R_c,\mu<0)=0$. For $i\in\mathcal B$, a scalar crossing $R_c$ outwards can return after reaching its outer turning point $r_t$. The decay optical depth between two radii $r_a$ and $r_b$ on the outward trajectory is
\begin{align}
 \tau_{ab}(E_\infty,l)=\int_{r_a}^{r_b}\dd r\,
 \frac{X(r)m_\phi\Gamma_\phi^0}
 {\sqrt{E_\infty^2/\alpha^2(r)-m_\phi^2-l^2/r^2}}\,,
 \label{eq:exterior-decay}
\end{align}
where $\Gamma_\phi^0$ is the total decay width in vacuum. Thus, for $r_t>R_c$,
\begin{align}
 f_i(R_c,-\mu)=e^{-2\tau_{ct}}f_i(R_c,\mu),\qquad \mu>0,
 \label{eq:return}
\end{align}
where the factor of two accounts for the outward and inward parts of the trajectory. At a turning point inside the star the two distributions coincide.

A bound scalar contributes directly to the net luminosity at $R_f$ only if it reaches $R_f$ and decays before crossing this sphere again. We neglect the energy carried back across this sphere by the decay products. Weighting the outgoing distribution at $R_c$ by the probability $P_f$ of a net outward crossing of $R_f$, we obtain for one real scalar
\begin{align}
 L_\phi^\infty(R_f)&=\frac{R_c^2}{\pi}
 \int_{m_\phi\alpha(R_c)}^\infty\dd E_\infty\,E_\infty p_c^2
 \int_0^1\dd\mu\,\mu f(R_c,E_\infty,\mu)\,P_f(E_\infty,l),\label{eq:dark-escaped-flux}\\
 P_f(E_\infty,l)&=
 \begin{cases}
 e^{-\tau_{cf}(E_\infty,0)}, & E_\infty\ge m_\phi,\\
 e^{-\tau_{cf}(E_\infty,l)}\left(1-e^{-2\tau_{ft}(E_\infty,l)}\right),
       & E_\infty<m_\phi,\ r_t>R_f,\\
 0,& E_\infty<m_\phi,\ r_t\le R_f ,
 \end{cases}
 \label{eq:net-weight}
\end{align}
where $p_c^2=E_\infty^2/\alpha^2(R_c)-m_\phi^2$. In the first line of Eq.~\eqref{eq:net-weight} we approximate the unbound trajectories outside $R_c$ by radial ones. For $\sin\theta=0$, the outward and inward fluxes of bound scalars cancel at $R_f$. Their distribution still enters the collision term for the unbound scalars through $b_{ij}$ and $S_{ij}$.

To separate the contributions to the unbound luminosity inside the star, we take the energy moment of Eq.~\eqref{eq:transport-all} for $i\in\mathcal U$,
\begin{align}
 \frac{\dd L_{\phi,\mathcal U}^\infty}{\dd r}
 =4\pi r^2 X\alpha^2\sum_{i\in\mathcal U} w_i E_i\,\frac12\int_{-1}^1\dd\mu\,C_i[f].
 \label{eq:volume}
\end{align}
The analogous expression for $\mathcal B$ is obtained by restricting the sum to $i\in\mathcal B$. In particular, scattering of a bound scalar into $\mathcal U$ contributes its full final energy to Eq.~\eqref{eq:volume}, whereas in the sum of the two equations the same collision contributes only the energy transferred by the nucleon.

We calculate the cooling bounds directly from Eq.~\eqref{eq:dark-escaped-flux}. For illustration, we discuss number, energy and streaming decoupling in a homogeneous core in the supplementary material.

\section{Supernova cooling constraints}\label{sec:dark-results}

We derive all the cooling bounds for $\lambda_{\rm eff}=0$. We first consider $\gpair=0$ and $\sin\theta=0$ separately and then allow both couplings to be nonzero. Since increasing either coupling can enhance both production and reabsorption, the scalar luminosity need not increase monotonically. For fixed $m_\phi$ and $\gpair$, we denote by $\smix_{\min}$ and $\smix_{\max}$ the lower and upper boundaries of the interval excluded by $L_\phi^\infty(R_f)>\Lcrit$, respectively.

We consider scalar masses up to $300\,\mathrm{MeV}$, starting at $1\,\mathrm{MeV}$ for $\gpair=0$ and $2\,\mathrm{MeV}$ otherwise. We vary $|\gpair|$ up to $2.50\,\mathrm{GeV}$, slightly above the bound in Eq.~\eqref{eq:invisible}. We neglect resonant single-scalar production through mixing with the longitudinal plasmon. This contribution can be important for $m_\phi\lesssim10\,\mathrm{MeV}$~\cite{Hardy:2016kme,Hardy:2024gwy} but vanishes for $\sin\theta=0$. Unless otherwise specified, we retain a single insertion of the linear or quadratic source in the amplitudes of Secs.~\ref{sec:SN-single} and~\ref{sec:dark-double} and include only scattering off individual nucleons.

\subsection{Single-scalar limit}\label{sec:single-bound}

\begin{figure}[!t]
\centering
\includegraphics[width=\linewidth]{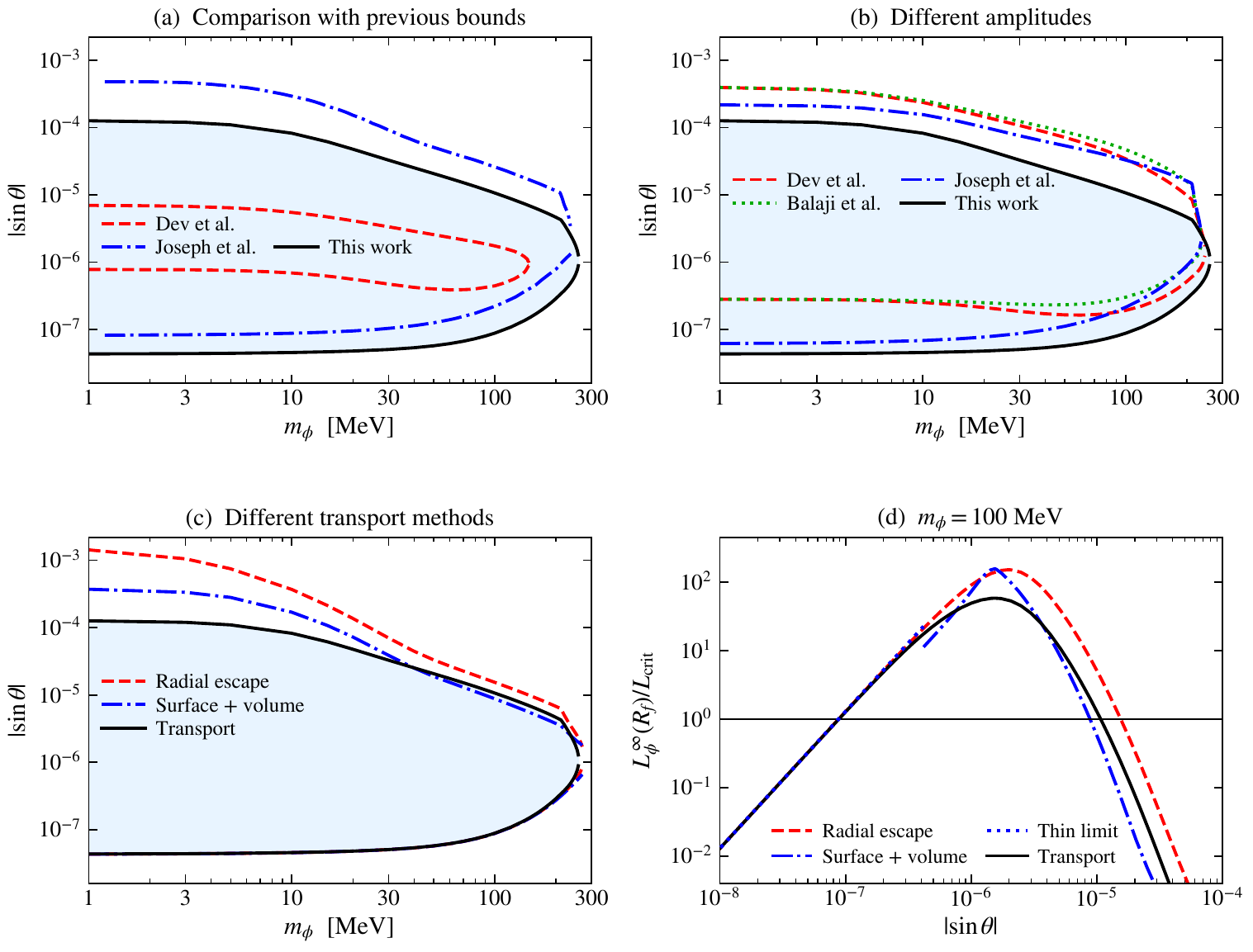}
\caption{Cooling bounds for $\gpair=0$. The blue regions in (a)--(c) are excluded by Eq.~\eqref{eq:criterion}. In (a) we compare our result with Fig.~5 of Ref.~\cite{Dev:2020eam} for a limiting luminosity of $3\times10^{53}\,\lumunit$ and Fig.~4 of Ref.~\cite{Joseph:2026nut} for SFHo-18.8. In (b) we vary only the bremsstrahlung amplitude and in (c) only the treatment of scalar propagation. For the blue dash-dotted contour in (c), we use the optically thin limit for the lower boundary and the sum of surface and volume emission for the upper one. The corresponding luminosities are shown separately in (d) for $m_\phi=100\,\mathrm{MeV}$. The horizontal line denotes $L_\phi^\infty(R_f)=\Lcrit$.}
\label{fig:single}
\end{figure}

In Fig.~\ref{fig:single}(a), we show the cooling constraint for $\gpair=0$. At $m_\phi=10\,\mathrm{MeV}$, for instance, we exclude $4.6\times10^{-8}\lesssim\smix\lesssim8.2\times10^{-5}$. Near the lower boundary, most of the produced scalars escape from the supernova and the bound is mainly determined by the production rate. With increasing $\smix$, $NN\phi\to NN$ becomes more efficient and the escaping scalars originate mainly from the cooler outer region. Decays before reaching $R_f$ further reduce the unbound flux, especially for $m_\phi>2m_\mu$. On the other hand, a bound scalar can decay outside $R_f$ before returning to the star. For $m_\phi=220\,\mathrm{MeV}$ and $\smix=10^{-6}$, the unbound and bound scalars contribute $3.32\,\Lcrit$ and $0.13\,\Lcrit$, respectively.

The bounds in Fig.~\ref{fig:single}(a) also depend on the stellar profile and the cooling criterion. For instance, the authors of Ref.~\cite{Dev:2020eam} used a homogeneous core and a limiting luminosity ten times that in Eq.~\eqref{eq:criterion}.

In Fig.~\ref{fig:single}(b), we use the amplitudes of Refs.~\cite{Dev:2020eam,Balaji:2022noj,Joseph:2026nut} in our conventions (see Appendix~\ref{app:spin}), keeping the stellar profile, couplings, phase space and treatment of scalar propagation fixed. For $m_\phi=100\,\mathrm{MeV}$, we obtain $\smix_{\min}\simeq1.9\times10^{-7}$, $3.0\times10^{-7}$ and $2.2\times10^{-7}$, respectively. With our amplitude, the production and absorption rates are larger and both boundaries shift to smaller values of $\smix$.

It is instructive to consider separately the mixed spin structure in Eq.~\eqref{eq:SN-single-Mt}. For this purpose, we set $\mathcal B_k^{(1)}=\mathcal B_l^{(1)}=0$ in Eq.~\eqref{eq:spin-tensor} for both $NN\to NN\phi$ and $NN\phi\to NN$, keeping $\mathcal F_k^{(1)}$ and $\mathcal F_l^{(1)}$ unchanged. For $m_\phi=100\,\mathrm{MeV}$, the lower boundary then decreases from $8.86\times10^{-8}$ to $7.12\times10^{-8}$ and the upper one from $1.07\times10^{-5}$ to $8.75\times10^{-6}$. Thus, the differences in Fig.~\ref{fig:single}(b) cannot be attributed to this term alone.

In Fig.~\ref{fig:single}(c), we fix the amplitude to that in Sec.~\ref{sec:SN-single} and vary the treatment of scalar propagation. In the radial approximation of Eq.~(4.4) of Ref.~\cite{Dev:2020eam}, we weight the local emissivity by the probability of escape along the outward radial direction. In the approximation of Eqs.~(4.6) and~(4.7) of Ref.~\cite{Joseph:2026nut}, we integrate the emissivity over the star without attenuation to obtain the lower boundary. For the upper boundary, we add half of the emission outside the decoupling sphere to the blackbody emission from its surface. In both approximations we consider only unbound scalars (see Appendix~\ref{app:profile}).

For $m_\phi=100\,\mathrm{MeV}$, we obtain $\smix_{\min}=8.80\times10^{-8}$ in the optically thin limit, $8.82\times10^{-8}$ for radial escape and $8.86\times10^{-8}$ by solving the transport equation (Fig.~\ref{fig:single}(d)). The decoupling sphere appears only for $\smix\gtrsim4.2\times10^{-7}$, where the blue dash-dotted curve starts. For the upper boundary, we obtain $\smix\simeq8.8\times10^{-6}$ from the sum of the surface and volume contributions, compared with $1.5\times10^{-5}$ for radial escape and $1.07\times10^{-5}$ from the transport equation. In this case both the distance traveled by the scalars and the energy dependence of the decoupling radius become important. For larger $m_\phi$, the optical depth can be of order one even at the lower boundary obtained in the optically thin approximation.

\subsection{Cooling bounds in the absence of mixing}\label{sec:zero}

\begin{figure}[!htbp]
\centering
\includegraphics[width=\linewidth]{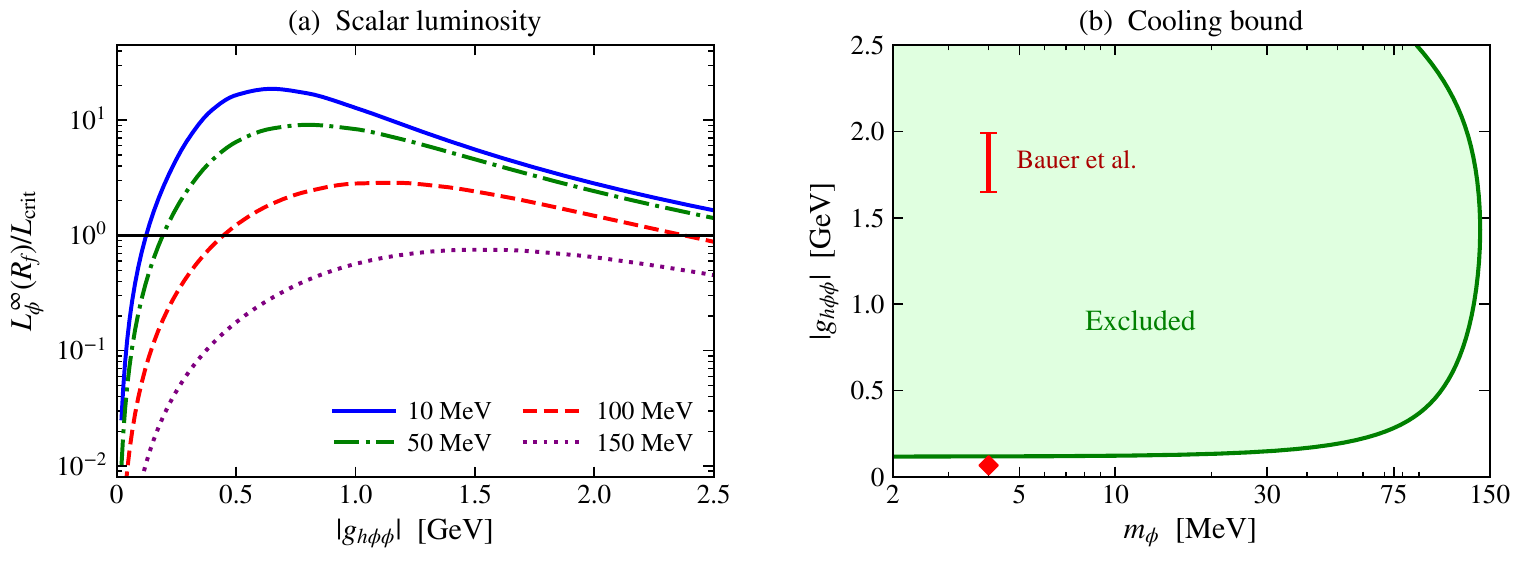}
\caption{Scalar luminosity as a function of $|\gpair|$ for different $m_\phi$ (a) and the corresponding cooling constraint in the $(m_\phi,|\gpair|)$ plane (b) for $\sin\theta=0$. The horizontal line in (a) denotes $L_\phi^\infty(R_f)=\Lcrit$. The green region in (b) is excluded. The diamond and the vertical bar give the estimates of the free-streaming and trapping boundaries, respectively, in the small-mass limit of Ref.~\cite{Bauer:2020nld}. Their positions along the mass axis are chosen for illustration.}
\label{fig:unmixed}
\end{figure}

For $\sin\theta=0$, the scalars are produced through $NN\to NN\phi\phi$. As shown in Fig.~\ref{fig:unmixed}(a), the luminosity first increases as $\gpair^2$. With increasing $|\gpair|$, scattering off nucleons delays the escape of the scalars. The resulting increase in the scalar number density enhances $NN\phi\phi\to NN$ and eventually reduces the luminosity.

For $m_\phi=10\,\mathrm{MeV}$, the excluded region in Fig.~\ref{fig:unmixed}(b) extends from $|\gpair|\simeq0.123\,\mathrm{GeV}$ to the largest value considered, $2.50\,\mathrm{GeV}$. Under the assumptions of Sec.~\ref{sec:dark-model}, we obtain $\bratio\simeq2.96\times10^{-4}$ at the lower boundary from Eq.~\eqref{eq:dark-higgs-invisible-width}.

For $m_\phi=100\,\mathrm{MeV}$, on the other hand, the excluded interval is
\begin{align}
 0.45\,\mathrm{GeV}\lesssim|\gpair|\lesssim2.38\,\mathrm{GeV}
 \qquad(\sin\theta=0,\ m_\phi=100\,\mathrm{MeV}).
 \label{eq:zero-example}
\end{align}
The entire interval is allowed by the ATLAS bound in Eq.~\eqref{eq:invisible}.

To see the importance of gravitationally bound scalars, let us take $|\gpair|=0.50\,\mathrm{GeV}$ at the same mass. Restricting the scalar momenta in $NN\leftrightarrow NN\phi\phi$ and $\phi N\to\phi N$ to $\mathcal U$, we obtain $L_\phi^\infty(R_f)=0.66\,\Lcrit$. Including gravitationally bound scalars increases the luminosity to $1.23\,\Lcrit$, even though their net flux at $R_f$ vanishes for $\sin\theta=0$. From Eq.~\eqref{eq:volume}, the net contributions from pair production and absorption with the second scalar in $\mathcal U$ and $\mathcal B$ are $0.662\,\Lcrit$ and $0.243\,\Lcrit$, respectively. Scattering within $\mathcal U$ contributes only $0.033\,\Lcrit$, while transitions between $\mathcal B$ and $\mathcal U$ contribute $0.292\,\Lcrit$. Replacing the nonrelativistic rate for double-scalar production and absorption by the relativistic one, we obtain $1.015\,\Lcrit$, only $1.5\%$ above the cooling limit (see Sec.~\ref{sec:inputs}).

For comparison, the authors of Ref.~\cite{Bauer:2020nld} used the emissivity of Ref.~\cite{Olive:2007aj} and an optical-depth criterion for trapping. In the small-$m_\phi$ limit, their two boundaries correspond to $|\gpair|=|\lambda_{HS}|v\simeq0.068\,\mathrm{GeV}$ and $1.65$--$1.99\,\mathrm{GeV}$, as indicated in Fig.~\ref{fig:unmixed}(b). The range quoted for the upper boundary is due to the different profiles assumed outside the core. The cooling criterion, nuclear amplitude and treatment of absorption and energy exchange also differ from ours.

For a light pseudoscalar $a$ coupled to the SM only through $\mathcal L\supset-g_{haa}ha^2/2$, Fig.~\ref{fig:unmixed} also applies with $(m_\phi,\gpair)\to(m_a,g_{haa})$, provided that $aa\to aa$ can likewise be neglected. For the derivative interaction $H^\dagger H\,\partial_\mu a\,\partial^\mu a$~\cite{Bauer:2017ris,Bauer:2020nld,Bauer:2022rwf,Gori:2026dfk}, however, the vertex is proportional to $(s-2m_a^2)/2$, where $s=m_h^2$ in $h\to aa$ but is typically of order $T^2$ in $NN\to NNaa$ for $m_a\ll T$.

\subsection{Cooling bounds at fixed trilinear coupling}\label{sec:fixedg}

\begin{figure}[!t]
\centering
\includegraphics[width=\linewidth]{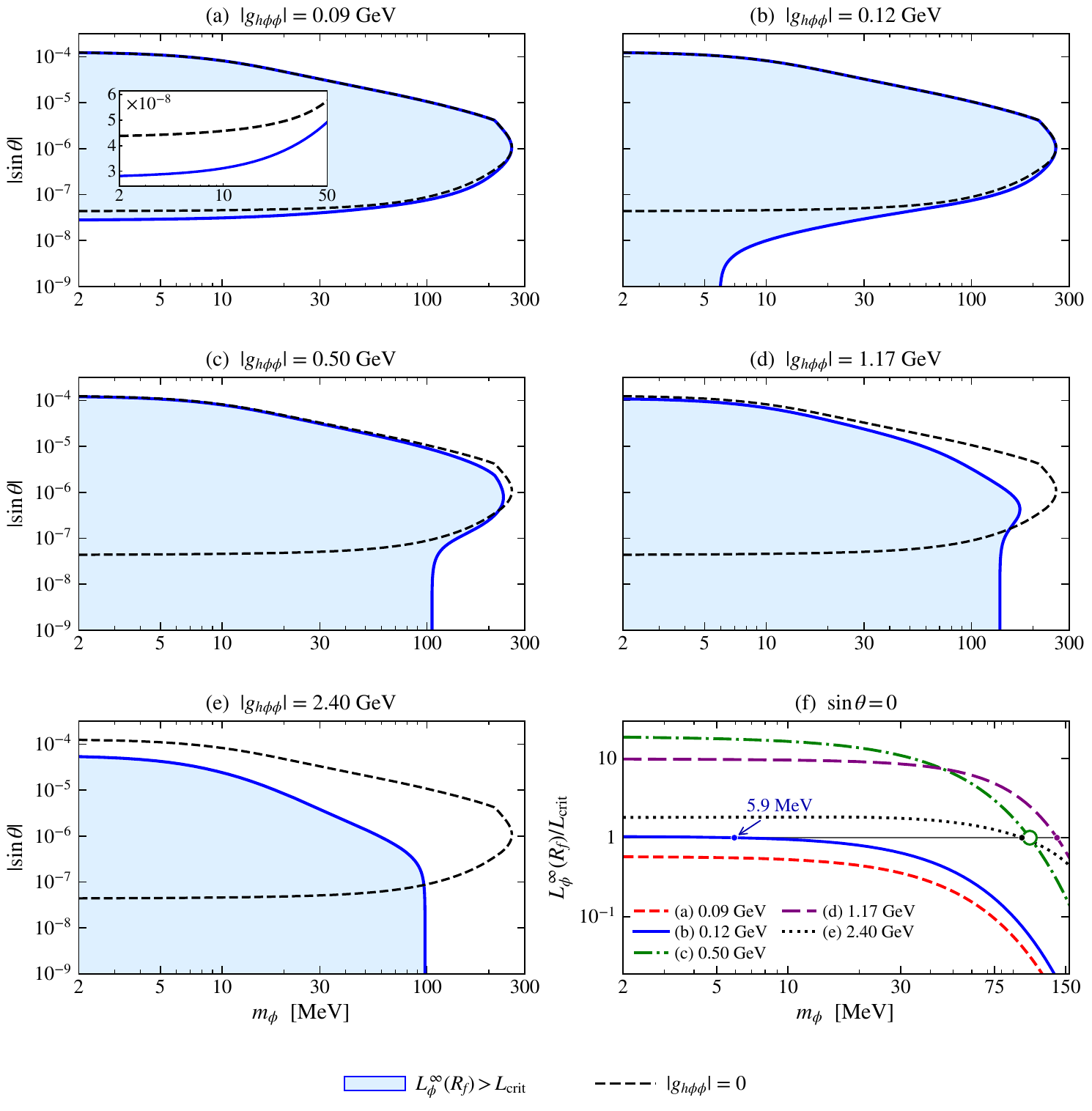}
\caption{Cooling bounds in the $(m_\phi,\smix)$ plane for the five values of $|\gpair|$ in (a)--(e). The blue regions are excluded and the black dashed curves correspond to $\gpair=0$. The inset in (a) shows $\smix_{\min}$ in units of $10^{-8}$. For the same couplings, we show in (f) the luminosities at $\sin\theta=0$. For each curve crossing the horizontal line, the intersection gives the largest mass excluded at vanishing mixing. For $L_\phi^\infty(R_f)|_{\sin\theta=0}>\Lcrit$, the blue regions extend to $\sin\theta=0$, which cannot be shown on a logarithmic scale. The open circle denotes the crossing for $|\gpair|=0.50\,\mathrm{GeV}$.}
\label{fig:fixedg}
\end{figure}

In Fig.~\ref{fig:fixedg}(a)--(e), we show the excluded regions in the $(m_\phi,\smix)$ plane for five values of $|\gpair|$. To see why even $|\gpair|=0.12\,\mathrm{GeV}$ can affect the bound, let us take $m_\phi=10\,\mathrm{MeV}$. From Eq.~\eqref{eq:dark-production-rate-ratio} with $\mathcal F\simeq8.8$ as in Sec.~\ref{sec:relative}, the two emissivities at $T=30\,\mathrm{MeV}$ are comparable for $\smix\simeq3.8\times10^{-8}$, close to the lower boundary for $\gpair=0$.

To estimate the change in the lower boundary, we consider the luminosities integrated over the stellar profile. In the free-streaming limit, the contributions from single- and double-scalar production add, with the former proportional to $\sin^2\theta$. We thus obtain
\begin{align}
 \frac{\smix_{\min}(\gpair)}{\smix_{\min}(0)}
 \simeq\left[1-\frac{L_\phi^\infty(R_f)|_{\sin\theta=0}}{\Lcrit}\right]^{1/2},
 \label{eq:weak-pair}
\end{align}
provided the pair luminosity is below $\Lcrit$.

For $m_\phi=10\,\mathrm{MeV}$ and $|\gpair|=0.09\,\mathrm{GeV}$, we obtain $0.529\,\Lcrit$ at vanishing mixing. From Eq.~\eqref{eq:weak-pair}, we thus expect $\smix_{\min}$ to decrease by $31\%$. As shown in the inset of Fig.~\ref{fig:fixedg}(a), $\smix_{\min}$ decreases from $4.58\times10^{-8}$ to $3.11\times10^{-8}$, i.e., by $32\%$, while the upper boundary changes by less than $1\%$. Even for $|\gpair|=0.05\,\mathrm{GeV}$, below the free-streaming bound estimated in Ref.~\cite{Bauer:2020nld}, we obtain $\smix_{\min}=4.18\times10^{-8}$.

For $|\gpair|=0.12\,\mathrm{GeV}$, the luminosity at vanishing mixing increases to $0.951\,\Lcrit$. Substituting this value into Eq.~\eqref{eq:weak-pair}, we obtain $\smix_{\min}\simeq1.01\times10^{-8}$, in good agreement with $\smix_{\min}=9.96\times10^{-9}$ obtained by solving the transport equation (Fig.~\ref{fig:fixedg}(b)). For $m_\phi=5\,\mathrm{MeV}$, on the other hand, we obtain $1.009\,\Lcrit$ already for $\sin\theta=0$. Thus, we exclude $\smix\lesssim1.10\times10^{-4}$, including $\sin\theta=0$. Since the luminosity exceeds $\Lcrit$ by only $0.9\%$, this conclusion is sensitive to the nucleon distribution and the bremsstrahlung rate (see Sec.~\ref{sec:inputs}).

For fixed $m_\phi$ and $|\gpair|$, the excluded region extends to $\sin\theta=0$ if
\begin{align}
 \left.L_\phi^\infty(R_f)\right|_{\sin\theta=0}>\Lcrit\,.
 \label{eq:zero-mixing-exclusion}
\end{align}
The values of $|\gpair|$ satisfying this condition are precisely those excluded in Fig.~\ref{fig:unmixed}(b). Under the assumption of a single excluded interval (Appendix~\ref{app:profile}), all $\smix<\smix_{\max}$ are then excluded.

For $|\gpair|=0.09\,\mathrm{GeV}$, none of the masses considered satisfies Eq.~\eqref{eq:zero-mixing-exclusion}. For $|\gpair|=0.12$, $0.50$, $1.17$ and $2.40\,\mathrm{GeV}$, the largest masses excluded at vanishing mixing are $m_\phi\simeq5.9$, $106$, $138$ and $98\,\mathrm{MeV}$, respectively, as shown in Fig.~\ref{fig:fixedg}(f). The last two couplings correspond to the projected HL-LHC sensitivity and a value just below the ATLAS upper bound, respectively. At the projected CEPC sensitivity, $|\gpair|=0.16\,\mathrm{GeV}$, the corresponding mass limit is about $36\,\mathrm{MeV}$.

To see the effect of the propagation of bound scalars, we first determine their distribution from the local rates alone (Appendix~\ref{app:gravity}). For $\sin\theta=0$ and $(m_\phi,|\gpair|)=(135\,\mathrm{MeV},1.17\,\mathrm{GeV})$ and $(82\,\mathrm{MeV},2.40\,\mathrm{GeV})$, we then obtain $L_\phi^\infty(R_f)/\Lcrit=1.04$ and $1.13$, respectively. Including the propagation of bound scalars increases these values to $1.09$ and $1.18$. Since the net flux of bound scalars at $R_f$ vanishes in either case, the change is due to their interactions with the unbound scalars inside the star.

The mass limit decreases again at large $|\gpair|$ due to trapping, as can be seen from Fig.~\ref{fig:unmixed}(b). For $m_\phi=100\,\mathrm{MeV}$, $|\gpair|=0.50\,\mathrm{GeV}$ lies inside the interval in Eq.~\eqref{eq:zero-example}, while $2.40\,\mathrm{GeV}$ lies above it. In the latter case, we find no excluded interval in $\smix$ at this mass.

For $m_\phi=200\,\mathrm{MeV}$, the production of two scalars is suppressed. Nevertheless, increasing $|\gpair|$ from zero to $0.50\,\mathrm{GeV}$ changes the excluded interval from
\begin{align}
 2.89\times10^{-7}\lesssim\smix\lesssim4.66\times10^{-6}
 \quad\text{to}\quad
 2.46\times10^{-7}\lesssim\smix\lesssim2.89\times10^{-6}.
 \label{eq:200-window}
\end{align}

The upper and lower boundaries thus decrease by $38\%$ and $15\%$, respectively. To understand the effect on the upper boundary, let us take $\smix=3\times10^{-6}$. For $\gpair=0$, we obtain $L_\phi^\infty(R_f)=3.55\,\Lcrit$. For $|\gpair|=0.50\,\mathrm{GeV}$, including $NN\leftrightarrow NN\phi\phi$ alone changes this result by less than $0.01\%$. Once we include $\phi N\to\phi N$ as well, the luminosity decreases to $0.93\,\Lcrit$. In particular, the net contribution of $NN\leftrightarrow NN\phi$ to Eq.~\eqref{eq:volume}, integrated up to $R_c$, decreases from $3.55\,\Lcrit$ to $1.22\,\Lcrit$. Thus, scattering off nucleons weakens the bound mainly by enhancing the reabsorption of scalars produced through mixing.

For $\smix=3.2\times10^{-7}$, on the other hand, the luminosity increases from $1.20\,\Lcrit$ to $1.36\,\Lcrit$. In this case the decrease of $0.43\,\Lcrit$ in the contribution of $NN\leftrightarrow NN\phi$ is more than compensated by the net contribution of $0.59\,\Lcrit$ from scattering between $\mathcal B$ and $\mathcal U$.

\FloatBarrier

\begin{figure}[!b]
\centering
\includegraphics[width=\linewidth]{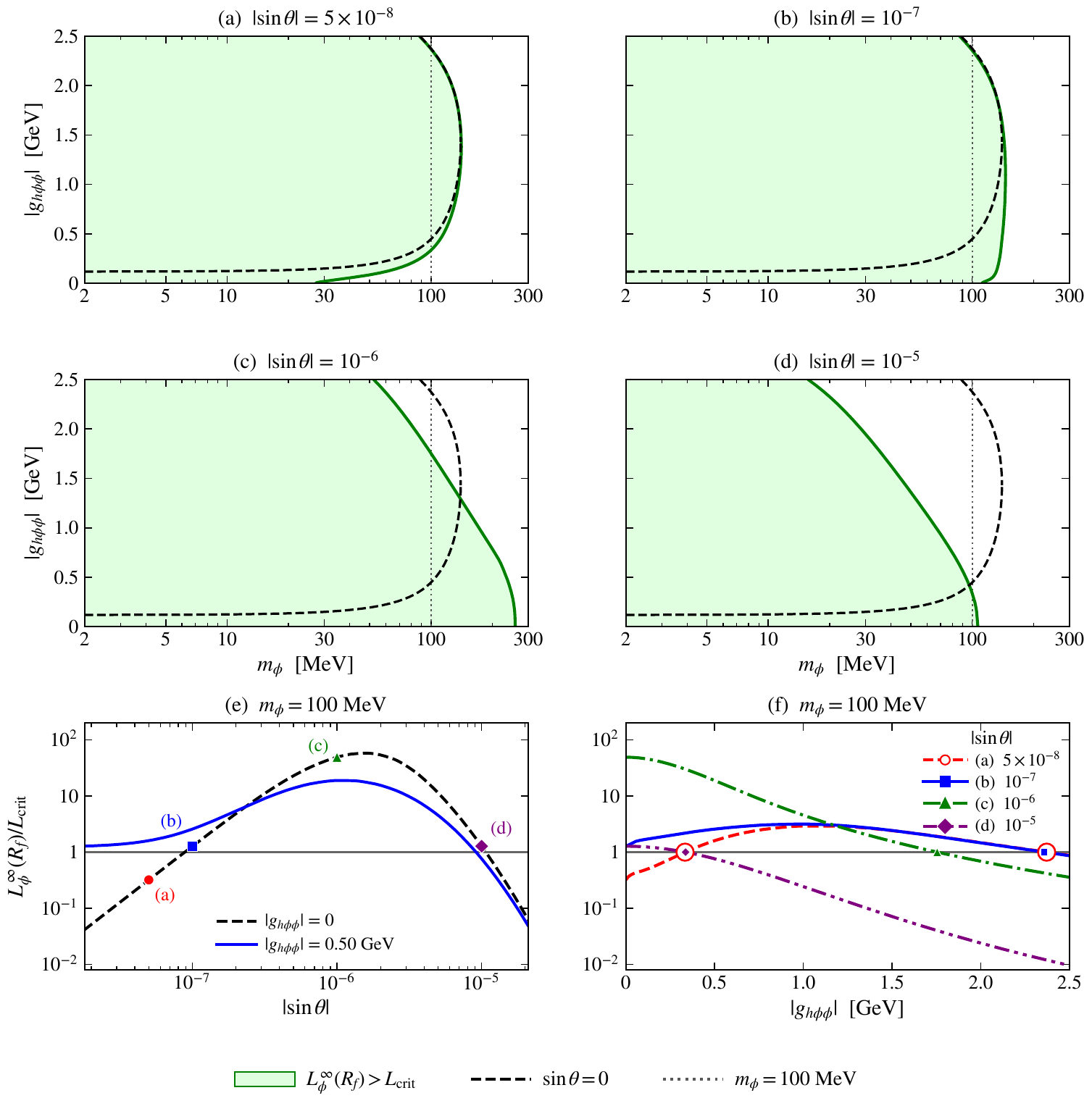}
\caption{Cooling bounds in the $(m_\phi,|\gpair|)$ plane for four values of $\smix$ (a)--(d). The green regions are excluded and the dashed curves correspond to $\sin\theta=0$. At $m_\phi=100\,\mathrm{MeV}$ (vertical dotted lines), we show the luminosity as a function of $\smix$ for $|\gpair|=0$ and $0.50\,\mathrm{GeV}$ in (e) and as a function of $|\gpair|$ for the four mixing angles in (f). The symbols in (e) give the luminosities at $\gpair=0$ and those in (f) mark the boundaries of the excluded intervals.}
\label{fig:fixedmix}
\end{figure}

\subsection{Cooling bounds at fixed mixing}\label{sec:fixedmix}

We next fix $\smix$ and vary $|\gpair|$, as shown in Fig.~\ref{fig:fixedmix}(a)--(d). The opposite effects of $\gpair$ on the luminosity can be seen by comparing $\smix=10^{-7}$ and $10^{-5}$ at $m_\phi=100\,\mathrm{MeV}$. For $\gpair=0$, the two luminosities are nearly equal, $1.27\,\Lcrit$ and $1.28\,\Lcrit$, respectively. For $|\gpair|=0.50\,\mathrm{GeV}$, however, the former increases to $2.57\,\Lcrit$, while the latter decreases to $0.76\,\Lcrit$.

As shown in Fig.~\ref{fig:fixedmix}(e), the two mixing angles lie on opposite sides of the maximum of the luminosity. For $\smix=10^{-7}$, the increase is close to the contribution of $1.23\,\Lcrit$ from double-scalar production at vanishing mixing. For $\smix=10^{-5}$, the scalars are already trapped and scattering off nucleons further enhances their reabsorption.

For $\smix=5\times10^{-8}$, single-scalar production alone is insufficient to saturate the cooling bound at this mass. Compared with the result for vanishing mixing in Eq.~\eqref{eq:zero-example}, the lower boundary in $|\gpair|$ decreases from $0.45$ to $0.33\,\mathrm{GeV}$, with little change in the upper boundary (Fig.~\ref{fig:fixedmix}(f)). For the other three mixing angles, including $\smix=10^{-6}$ near the maximum, $\gpair=0$ is already excluded. The excluded intervals in $|\gpair|$ thus extend from zero up to $2.36$, $1.75$ and $0.34\,\mathrm{GeV}$ for $\smix=10^{-7}$, $10^{-6}$ and $10^{-5}$, respectively.

\subsection{Dependence on the adopted approximations}\label{sec:inputs}

\begin{figure}[!htbp]
\centering
\includegraphics[width=\linewidth]{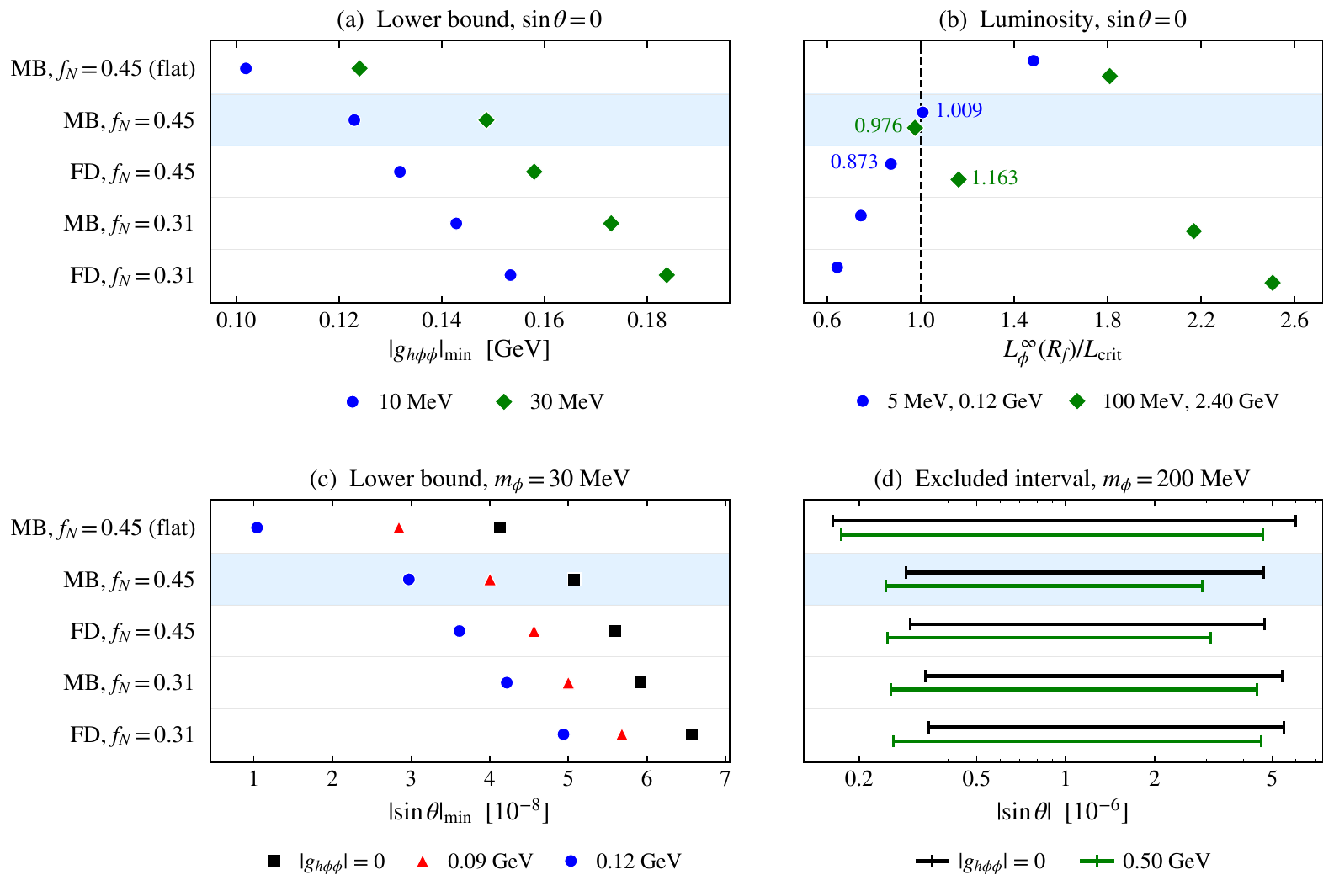}
\caption{Dependence of the cooling bounds on gravity, the nucleon distribution and $f_N$. We set $\alpha=X=1$ in the first row. The shaded row corresponds to Figs.~\ref{fig:single}--\ref{fig:fixedmix}. MB and FD denote Maxwell--Boltzmann and Fermi--Dirac distributions, respectively, with Pauli blocking included for FD. The dashed line in (b) denotes $\Lcrit$.}
\label{fig:inputs}
\end{figure}

In Fig.~\ref{fig:inputs} we vary the treatment of gravity, the nucleon distribution and $f_N$, keeping $T(r)$ and $\rho(r)$ of SFHo-18.8 fixed. The Maxwell--Boltzmann distribution in Eq.~\eqref{eq:per-spin} gives $f_a^N(\bm 0)\simeq4.4$ at the center of the star. We thus also consider a free Fermi gas with Pauli blocking (Appendix~\ref{app:numerics}).

Let us reconsider the example at $m_\phi=100\,\mathrm{MeV}$ in Fig.~\ref{fig:fixedmix}(e). For all four choices of the nucleon distribution and $f_N$ with gravity included, increasing $|\gpair|$ from zero to $0.50\,\mathrm{GeV}$ enhances the luminosity by a factor of $2.03$--$2.32$ for $\smix=10^{-7}$ and reduces it by $24$--$40\%$ for $\smix=10^{-5}$. The exclusion of a given point can, however, change. For $\sin\theta=0$ and $|\gpair|=0.50\,\mathrm{GeV}$, the Fermi gas with $f_N=0.31$ gives $0.89\,\Lcrit$, compared with $1.23\,\Lcrit$ in Sec.~\ref{sec:zero}.

For $m_\phi=10\,\mathrm{MeV}$, the lower boundary in $\smix$ disappears at $|\gpair|\simeq0.102$--$0.153\,\mathrm{GeV}$ (Fig.~\ref{fig:inputs}(a)). For $f_N=0.45$ and vanishing mixing, replacing the Maxwell--Boltzmann gas by the Fermi gas decreases $L_\phi^\infty(R_f)/\Lcrit$ from $1.009$ to $0.873$ at $(m_\phi,|\gpair|)=(5\,\mathrm{MeV},0.12\,\mathrm{GeV})$. The lower boundary thus reappears at $\smix\simeq1.70\times10^{-8}$. In the trapping regime, at $(100\,\mathrm{MeV},2.40\,\mathrm{GeV})$, the same replacement increases the ratio from $0.976$ to $1.163$ (Fig.~\ref{fig:inputs}(b)).

At $m_\phi=30\,\mathrm{MeV}$, increasing $|\gpair|$ from zero to $0.12\,\mathrm{GeV}$ lowers $\smix_{\min}$ by $25$--$41\%$ with gravity and by $75\%$ without gravity (Fig.~\ref{fig:inputs}(c)). At $200\,\mathrm{MeV}$, increasing $|\gpair|$ from zero to $0.50\,\mathrm{GeV}$ lowers $\smix_{\max}$ by $16$--$38\%$ (Fig.~\ref{fig:inputs}(d)). The lower boundary decreases by $15$--$24\%$ with gravity, whereas it increases by $7\%$ without gravity.

Since small-angle scattering is less efficient in reducing the outward flux, the isotropic approximation overestimates the effect of $\phi N\to\phi N$. At $m_\phi=200\,\mathrm{MeV}$ and $|\gpair|=0.50\,\mathrm{GeV}$, including the angular dependence increases $\smix_{\max}$ from $2.54\times10^{-6}$ to $2.89\times10^{-6}$. At vanishing mixing, the mass limit increases from $87$ to $98\,\mathrm{MeV}$ for $|\gpair|=2.40\,\mathrm{GeV}$ but changes by less than $1\,\mathrm{MeV}$ for $|\gpair|=0.50\,\mathrm{GeV}$.

With the relativistic rates for single-scalar bremsstrahlung and elastic scattering (Appendix~\ref{app:profile}), we find at $m_\phi=200\,\mathrm{MeV}$ that $\smix_{\max}$ decreases from $5.09\times10^{-6}$ to $3.22\times10^{-6}$ as $|\gpair|$ increases from zero to $0.50\,\mathrm{GeV}$. The relative change is thus $37\%$, close to the $38\%$ in Eq.~\eqref{eq:200-window}. For $\sin\theta=0$ and $|\gpair|=0.50\,\mathrm{GeV}$, the relativistic double-scalar bremsstrahlung rate lowers the mass limit from about $106$ to $100\,\mathrm{MeV}$. With the nonrelativistic rates and $\Lcrit=4.4\times10^{52}\,\lumunit$, we obtain about $95\,\mathrm{MeV}$.

For $\sin\theta=0$ and $|\gpair|=1.17\,\mathrm{GeV}$, we have also included $\mu^+\mu^-\leftrightarrow\phi\phi$ and $\phi\phi\to\pi\pi$ near the mass limit (Appendix~\ref{app:numerics}). At $m_\phi=135\,\mathrm{MeV}$, the former increases $L_\phi^\infty(R_f)/\Lcrit$ from $1.087$ to $1.147$, while the latter alone reduces it to $1.069$. Including both changes the ratio from $1.087$ to $1.128$ at $135\,\mathrm{MeV}$ and from $0.928$ to $0.969$ at $140\,\mathrm{MeV}$.

\FloatBarrier
\begin{figure}[!htb]
\centering
\includegraphics[width=\linewidth]{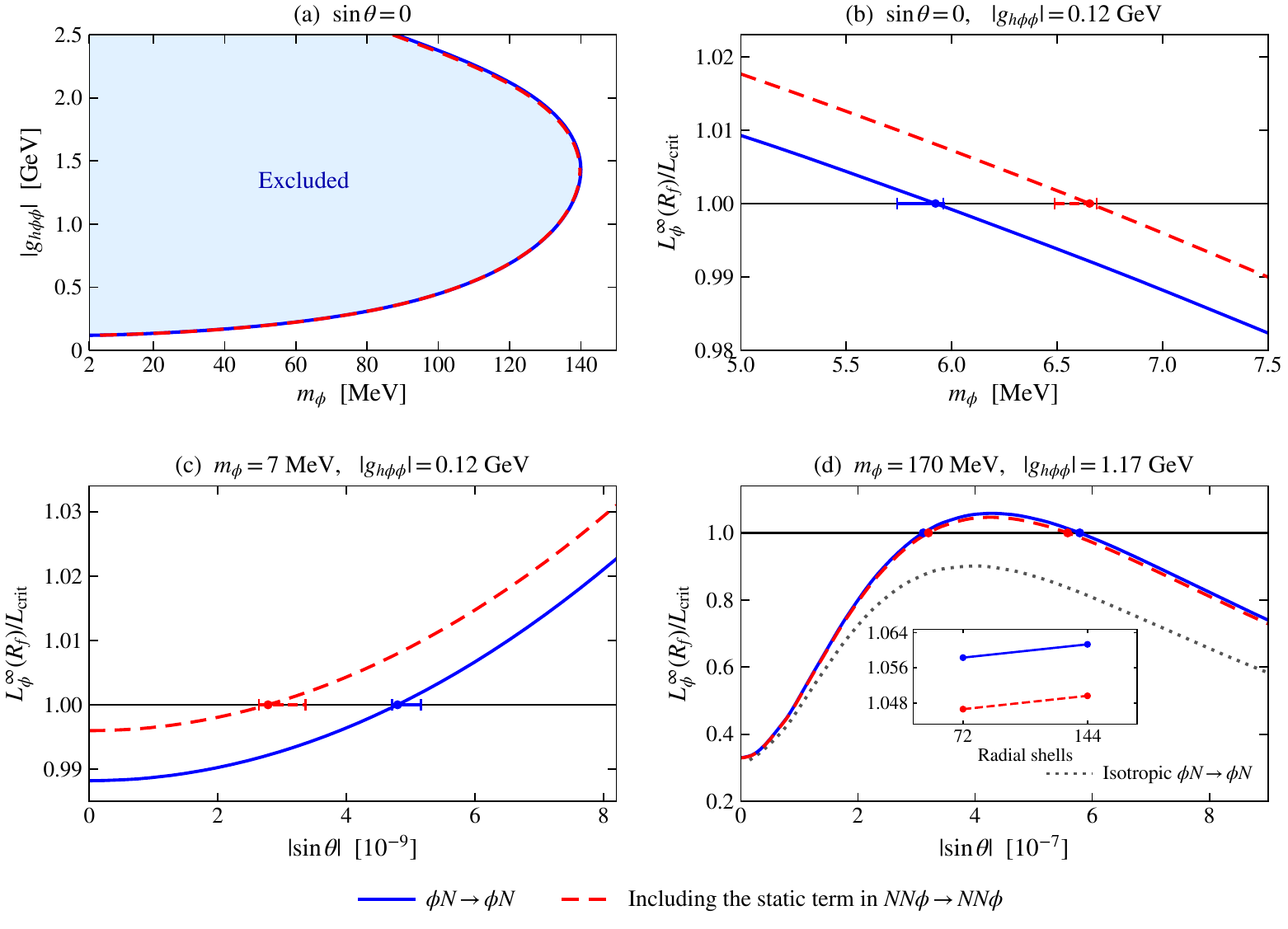}
\caption{Cooling bounds and luminosities with $\phi N\to\phi N$ alone (blue solid) and with the additional static contribution to $NN\phi\to NN\phi$ (red dashed). The blue region in (a) is excluded for $S_{ij}=S_{ij}^N$. The dashed curve starts at $5\,\mathrm{MeV}$. The horizontal lines denote $\Lcrit$. The bars in (b) and (c) show the spread of the crossings for four independent nuclear integrations. The dotted curve in (d) assumes isotropic $\phi N\to\phi N$ without the static term. The inset compares the maxima for $72$ and $144$ shells.}
\label{fig:static}
\end{figure}

In Fig.~\ref{fig:static} we add the angle-averaged static contribution to $NN\phi\to NN\phi$ (Appendix~\ref{app:numerics}). For $|\gpair|=0.12\,\mathrm{GeV}$ the luminosity varies slowly with $m_\phi$ near $\Lcrit$. An increase of less than $1\%$ shifts the mass limit at vanishing mixing from $5.9$ to $6.7\,\mathrm{MeV}$ and lowers $\smix_{\min}$ at $7\,\mathrm{MeV}$ from $4.8\times10^{-9}$ to $2.8\times10^{-9}$ (Fig.~\ref{fig:static}(b) and (c)).

For $m_\phi=170\,\mathrm{MeV}$ and $|\gpair|=1.17\,\mathrm{GeV}$, including the angular dependence of $\phi N\to\phi N$ increases the maximum luminosity from $0.90\,\Lcrit$ to $1.06\,\Lcrit$ (Fig.~\ref{fig:static}(d)). We then exclude $3.12\times10^{-7}\lesssim\smix\lesssim5.79\times10^{-7}$. Adding the static term narrows the interval to $(3.20$--$5.58)\times10^{-7}$.

Since the principal value contributes at the same order, Fig.~\ref{fig:static} alone cannot determine the full effect of $NN\phi\to NN\phi$. Nuclear correlations also affect bremsstrahlung~\cite{Raffelt:1993ix,Hannestad:1997gc,Carenza:2019pxu,Dev:2021kje}. In the soft radiation limit one can use the measured $NN$ cross sections~\cite{Hanhart:2000ae,Hardy:2024gwy}.

For $|\gpair|=0.50\,\mathrm{GeV}$, Higgs exchange contributes $-4.8\times10^{-5}$ to $\lambda_{\rm eff}$. Without the cancellation, the mean free path for $\phi\phi\to\phi\phi$ at $r=8.4\,\mathrm{km}$ would be $5.6\,\mathrm{cm}$ for $m_\phi=10\,\mathrm{MeV}$ and $\sin\theta=0$, compared with $0.70\,\mathrm{km}$ for $\phi N\to\phi N$. For this estimate we average $\sigma_{\phi\phi}=\lambda_{\rm eff}^2/(32\pi s)$ times the M{\o}ller velocity over the isotropic part of the distribution for $\lambda_{\rm eff}=0$, neglecting Bose enhancement. The two lengths coincide for $|\lambda_{\rm eff}|\simeq4.3\times10^{-7}$. Self-scattering conserves the total scalar energy and momentum and need not lead to trapping~\cite{Fiorillo:2024upk}. It can, however, redistribute energy between bound and unbound scalars and affect reabsorption.

\section{Conclusions}\label{sec:dark-conclusions}

In this work, we have studied how the trilinear coupling $\gpair$ affects the supernova cooling bound on the mixing angle between a light scalar $\phi$ and the SM Higgs boson. We have set the cubic self-coupling of $\phi$ and the effective quartic coupling $\lambda_{\rm eff}$ to zero. The latter assumption requires fine tuning for $\gpair\ne0$.

We have revisited the nonrelativistic expansion of the amplitude for $NN\to NN\phi$ and derived the amplitude for $NN\to NN\phi\phi$ using the same power counting. In the OPE approximation, the nucleons and the exchanged pion contribute at the same order in both processes. For double-scalar production, the invariant mass squared of the pair replaces $m_\phi^2$ in the hadronic matrix element and can remain nonzero for $m_\phi\to0$.

We find that $\gpair$ can have opposite effects on the luminosity at the same scalar mass. For $m_\phi=100\,\mathrm{MeV}$ and $\smix=10^{-7}$, increasing $|\gpair|$ from zero to $0.50\,\mathrm{GeV}$ enhances the luminosity by a factor of $2.0$--$2.3$ due to double-scalar production. For $\smix=10^{-5}$, however, scattering off nucleons enhances reabsorption and the luminosity decreases by $24$--$40\%$, depending on the nucleon distribution and $f_N$.

Even for $\sin\theta=0$, double-scalar production alone can exceed the cooling limit. With our reference inputs, we obtain $|\gpair|\simeq0.123\,\mathrm{GeV}$ at the lower boundary for $m_\phi=10\,\mathrm{MeV}$, corresponding to $\bratio\simeq2.96\times10^{-4}$. For $|\gpair|=0.50\,\mathrm{GeV}$, the excluded region extends to $\sin\theta=0$ from $m_\phi=2\,\mathrm{MeV}$, the lowest mass considered, up to about $106\,\mathrm{MeV}$. The relativistic double-scalar bremsstrahlung rate lowers this mass limit to about $100\,\mathrm{MeV}$.

One scalar in a pair can escape while the other remains gravitationally bound. The latter can also gain enough energy through $\phi N\to\phi N$ to escape. At $m_\phi=100\,\mathrm{MeV}$, $\sin\theta=0$ and $|\gpair|=0.50\,\mathrm{GeV}$, including bound scalars increases the luminosity from $0.66\,\Lcrit$ to $1.23\,\Lcrit$.

At $m_\phi=200\,\mathrm{MeV}$, double-scalar production is suppressed. Nevertheless, increasing $|\gpair|$ from zero to $0.50\,\mathrm{GeV}$ lowers $\smix_{\max}$ by $16$--$38\%$. For our reference inputs at $m_\phi=170\,\mathrm{MeV}$ and $|\gpair|=1.17\,\mathrm{GeV}$, we find an excluded interval only after including the angular dependence of $\phi N\to\phi N$. We have included the static term in $NN\phi\to NN\phi$ only for comparison, since the principal value contributes at the same order.

For $\lambda_{\rm eff}\ne0$, scalar self-scattering can be much more frequent than scattering off nucleons. We leave a study of its effect on the cooling bounds to future work. A further limitation of our calculation is the use of a fixed supernova profile. For sufficiently large $\smix$ or $|\gpair|$, energy transport by scalars can modify the stellar profile. A self-consistent calculation would then require a time-dependent hydrodynamic simulation including both scalar and neutrino transport.

In the Type-I two-Higgs-doublet model, the Yukawa couplings of a light CP-even scalar can be strongly suppressed at large $\tan\beta$. If the $h\phi\phi$ coupling is also small at tree level, loop corrections~\cite{Krause:2016xku} can be important for double-scalar production. In view of our results, the supernova cooling bounds adopted in Refs.~\cite{Kling:2022uzy,Qi:2025qsj} should be reconsidered. We will present a dedicated study of loop-induced double-scalar production in this model and the resulting cooling bounds in a separate publication.

\begin{acknowledgments}
I thank Chui-Fan Kong and Yi Chung for useful suggestions.
I am grateful to Yongchao Zhang for sharing the code used in Ref.~\cite{Dev:2020eam} and to Anirudhan A.~Madathil for rechecking the upper bounds on $\smix$ from supernova cooling in Ref.~\cite{Joseph:2026nut}.
I used ChatGPT (OpenAI) to help revise and proofread the manuscript, improve my numerical code and adapt \texttt{SedonuGR} for the comparison in Appendix~\ref{app:profile}.
I take full responsibility for the calculations, results and conclusions presented in this work.
This work is supported by IBS under project code IBS-R018-D1.
\end{acknowledgments}

\appendix

\section{Comparison of the single-scalar amplitudes}\label{app:spin}

For the comparison in Fig.~\ref{fig:single}(b), we express the amplitudes of Refs.~\cite{Dev:2020eam,Balaji:2022noj,Joseph:2026nut} in our conventions. We set $\mathcal B_k^{(1)}=0$ and write $\mathcal F_k^{(1)}=\sin\theta\,F_k$ in Eqs.~\eqref{eq:spin-tensor}--\eqref{eq:SN-single-spin-summed}, keeping the same kinematics and spin sums.

From Eqs.~(A.24)--(A.29) of Ref.~\cite{Dev:2020eam} and the correction in Eq.~(A.3) of Ref.~\cite{Balaji:2022noj}, we obtain
\begin{align}
 F_k=\eta\,\frac{y_{hNN}m_\phi^2}{m_N E_\phi^2}
 +\frac{2m_\phi^2+11m_\pi^2}{9vD_k},
\end{align}
where $\eta=2$ and $1$ for Refs.~\cite{Dev:2020eam} and~\cite{Balaji:2022noj}, respectively. To see the origin of the pion contribution, we use $(k-q)^2=m_\phi^2$ to rewrite the vertex in Eq.~\eqref{eq:SN-single-pion-vertex} as
\begin{align}
 \mathcal A_1(k,q)=\frac{\sin\theta}{9v}
 \big[2(k^2-m_\pi^2)+2(q^2-m_\pi^2)-2m_\phi^2-11m_\pi^2\big].
\end{align}
Evaluating the vertex alone at $k^2=q^2=m_\pi^2$ reproduces the pion term in the above expression for $F_k$. For the exchanged pions, however, the first two terms each cancel one pion propagator in $\mathcal M_e$. We retain both terms for the choice of pion fields in Sec.~\ref{sec:dark-model}. A field redefinition can shift such terms into contact interactions, leaving the full on-shell amplitude unchanged~\cite{Fearing:1999fw}.

Using Eqs.~(A.14)--(A.16) of Ref.~\cite{Joseph:2026nut}, we obtain
\begin{align}
 F_k={}&\frac{4\bm k^2/9+5m_\pi^2/3}{vD_k}
 +\frac{y_{hNN}}{m_N E_\phi^2}
 \left[\frac{(2k\cdot k_\phi-m_\phi^2)(x_k+m_\phi^2)}{D_k}
 -m_\phi^2-\frac{\mathcal R_\phi}{m_NE_\phi}\right],
\end{align}
where $k^0=(\bm p_2^2-\bm p_4^2)/(2m_N)$, $k\cdot k_\phi=k^0 E_\phi-x_k$ and $x_k=\bm k\cdot\bm k_\phi$. In all three cases, we obtain $F_l$ by interchanging $p_3$ and $p_4$. We impose three-momentum conservation and combine the direct and exchange contributions as in Eq.~\eqref{eq:SN-single-spin-summed}.

As a check, we have also expanded the nucleon Lagrangian in $1/m_N$~\cite{Long:2010kt}. In the Foldy--Wouthuysen basis, the mixed interaction of the Pauli field $\mathcal N$ with $\phi$ and $\Pi=\tau^a\pi^a$ is~\cite{Zaikin:2004qt}
\begin{align}
 \mathcal L_{\phi\pi NN}^{\rm NR}=\frac{g_{\phi NN}g_{pp\pi}}{4m_N^2}
 \mathcal N^\dagger\left(2\phi\,\bm\sigma\cdot\bm\nabla\Pi+
 \Pi\,\bm\sigma\cdot\bm\nabla\phi\right)\mathcal N .
 \label{eq:SN-NR-mixed-contact}
\end{align}
Combining this interaction with the two nucleon time orderings and their recoil corrections reproduces Eq.~\eqref{eq:SN-single-nucleon}. The mixed spin structure again originates from the shift of the pion momentum.

To check the power counting in Eq.~\eqref{eq:SN-single-power}, we compare our leading-order result in Eq.~\eqref{eq:SN-single-Mt} with the sum of the relativistic amplitudes in Eq.~\eqref{eq:SN-relativistic-amplitudes} for each spin configuration. For this purpose, we take $y_{hNN}=1.71\times10^{-3}$, $\bm p_1=-\bm p_2=Q\hat{\bm z}$, $m_\pi=0.8Q$, $E_\phi=0.56 Q^2/m_N$ and $\bm k_\phi=0.85 E_\phi(1,2,3)/\sqrt{14}$. We choose $\bm p_{3,4}=-\bm k_\phi/2\pm p_f(2,-1,1)/\sqrt{6}$, where $p_f$ is determined by relativistic energy conservation.

Denoting the relativistic amplitude by $\mathcal M_t^{\rm rel}$, we obtain $\|\mathcal M_t^{\rm rel}-\mathcal M_t^{\phi,\rm lead}\|/\|\mathcal M_t^{\rm rel}\|=0.0363$, $0.0183$ and $0.00922$ for $\epsilon=0.10$, $0.05$ and $0.025$, respectively, where the squared norm denotes the sum over all spin configurations. The relative difference decreases approximately linearly with $\epsilon$ and is only $0.00116$ for $\epsilon=0.003125$. Omitting only the term proportional to $\mathcal B_k^{(1)}$ increases the difference to $0.197$ at the same $\epsilon$.

\section{Collision kernels}\label{app:numerics}

To calculate the collision kernels in Eq.~\eqref{eq:dark-pair-gain-loss}, we first integrate over the nucleon phase space and define the nuclear response function
\begin{align}
 \mathcal W_j(K)={}&\sum_{ab}\mathcal S_{ab}\int
 \left(\prod_{\alpha=1}^{4}\dd\Pi_{p_\alpha}\right)
 (2\pi)^4\delta^{(4)}(p_1+p_2-p_3-p_4-K)\nonumber\\
 &\times f_a^N(\bm p_1)f_b^N(\bm p_2)
 \sum_{\rm spins}|\mathcal M_{ab}^{(j)}(K)|^2,
 \qquad j=1,2,
 \label{eq:em-nuclear}
\end{align}
where $K$ is the four-momentum carried by the emitted scalar ($j=1$) or scalar pair ($j=2$) and $\dd\Pi_p=\dd^3\bm p/[(2\pi)^3\,2E_p]$. In the nonrelativistic approximation, we take $E_p=m_N$ in $\dd\Pi_p$ and $E_p=m_N+\bm p^2/(2m_N)$ in the energy $\delta$ function. The sum runs over $pp$, $nn$ and $np$, with the symmetry factors $\mathcal S_{pp}=\mathcal S_{nn}=1/4$ and $\mathcal S_{np}=1$ for the initial- and final-state nucleons.

In practice, we calculate the absorption rate and obtain the emission rate by detailed balance. In the inverse reaction, nucleons $3$ and $4$ are in the initial state. We sample their momenta according to Eq.~\eqref{eq:per-spin}. For an absorbed four-momentum $K=(\Omega,\bm K)$, energy and momentum conservation give
\begin{equation}
 p_{\rm rel}^2=\frac{|\bm p_3-\bm p_4|^2}{4}
 +m_N\Omega-\frac{(\bm p_3+\bm p_4)\cdot\bm K}{2}
 -\frac{\bm K^2}{4},
 \label{eq:phase-abs}
\end{equation}
where $p_{\rm rel}$ is the magnitude of the relative momentum of the two final-state nucleons. Integrating over $p_{\rm rel}$ with the energy $\delta$ function gives $m_N p_{\rm rel}/2$ for $p_{\rm rel}^2>0$ and zero otherwise.

For $\phi N\to\phi N$, we can perform the integral over the nucleon momentum analytically. Using Eqs.~\eqref{eq:recoil} and~\eqref{eq:per-spin}, we obtain the response function
\begin{align}
 S_N(Q_t,\nu)=\frac{n_B}{Q_t}\sqrt{\frac{2\pi m_N}{T}}
 \exp\left[-\frac{m_N}{2T}\left(\frac{\nu}{Q_t}-\frac{Q_t}{2m_N}\right)^2\right],
\qquad Q_t=|\bm Q_t|.
 \label{eq:mb-response}
\end{align}
Defining $d_i=w_i/(2E_i)$, we can now write the bremsstrahlung and scattering kernels as
\begin{align}
 a_i^{(1)}h_i&=d_i\mathcal W_1(k_i),&
 b_{ij}h_ih_j&=d_id_j\left\langle\mathcal W_2(k_i+k_j)\right\rangle,\nonumber\\
 S_{ij}^{N}&=d_id_j C_N^2\left\langle S_N(|\bm k_i-\bm k_j|,E_i-E_j)\right\rangle,&
S_{ij}&=S_{ij}^{N},
 \label{eq:bins}
\end{align}
where $k_i$ is the on-shell scalar four-momentum in the $i$th group and $a_i^{(1)}$ denotes the contribution of $NN\phi\to NN$ to $a_i$. The brackets denote the average $\frac12\int_{-1}^{1}\dd\cos\vartheta$, where $\vartheta$ is the angle between $\bm k_i$ and $\bm k_j$. For $\phi N\to\phi N$, the moments entering Eq.~\eqref{eq:elastic-angular} are
\begin{align}
 S^{N,(n)}_{ij}=S^N_{ij}\,
 \frac{\left\langle P_n(\cos\vartheta) S_N(Q_t,\nu)\right\rangle}
      {\left\langle S_N(Q_t,\nu)\right\rangle},\qquad
 Q_t^2=p_i^2+p_j^2-2p_ip_j\cos\vartheta,\quad \nu=E_i-E_j .
 \label{eq:elastic-moments}
\end{align}
We evaluate the ratio in Eq.~\eqref{eq:elastic-moments} using $48$ Gauss--Legendre points in $Q_t$, including for $i=j$. For the red dashed curves in Fig.~\ref{fig:static}, we add $S_{ij}^{NN,\rm stat}$ only to $S_{ij}^{(0)}$. To obtain $S_{ij}^{NN,\rm stat}$, we replace the production amplitude in Eq.~\eqref{eq:em-nuclear} by the static amplitude in Eq.~\eqref{eq:current-static} and its exchange contribution, take $K=k_j-k_i$ and multiply the angular average by $d_i d_j$.
Since $\mathcal T_{ab}$ in Eq.~\eqref{eq:current-static} is in general not symmetric, the spin sums in Eq.~\eqref{eq:SN-single-spin-summed} are obtained by using
\begin{align*}
 \mathcal W_k&=\mathrm{tr}(\mathcal T_k\mathcal T_k^T),\qquad
 \mathcal W_l=\mathrm{tr}(\mathcal T_l\mathcal T_l^T),\\
 \mathcal W_{kl}&=\mathrm{tr}(\mathcal T_k)\mathrm{tr}(\mathcal T_l)
 -\mathrm{tr}(\mathcal T_k\mathcal T_l)-\mathrm{tr}(\mathcal T_k\mathcal T_l^T),
\end{align*}
where $\mathcal T_k=\mathcal T$, $\mathcal T_l=\mathcal T_k|_{3\leftrightarrow4}$ and the right-hand sides of Eq.~\eqref{eq:SN-single-spin-summed} acquire an overall factor $\gpair^2/m_h^4$.

For nearly elastic scattering, $S_N$ is sharply peaked around $E_j=E_i$ at small momentum transfer. For $j=i$, the terms quadratic in $f_i$ cancel between gain and loss. The corresponding term in $w_i C_i$ has a vanishing angular average, while its first moment for scattering off individual nucleons is $-(S_{ii}^N-S_{ii}^{N,(1)})H_i$. Such scattering thus attenuates the flux without changing the number of scalars in the group. To calculate $S^N_{ii}$ for $i\in\mathcal U$ in Figs.~\ref{fig:unmixed}--\ref{fig:static}, we first integrate over the final energy at fixed $Q_t$. From Eq.~\eqref{eq:mb-response} we obtain
\begin{align}
 R_i^N&=\frac{d_i C_N^2 n_B}{8\pi p_i}
 \int_0^{p_i+p_{\max}}\dd Q_t\,Q_t
 \left[\operatorname{erf}z(E_l)-\operatorname{erf}z(E_h)\right],
 \label{eq:elastic-total}\\
 z(x)&=\sqrt{\frac{m_N}{2T}}\left(\frac{E_i-x}{Q_t}-\frac{Q_t}{2m_N}\right),\qquad
 S_{ii}^N=R_i^N-\!\!\sum_{\substack{j\in\mathcal U\\ j\ne i}}S^N_{ij}.
 \label{eq:elastic-diag}
\end{align}
In Eq.~\eqref{eq:elastic-total}, $E_{l,h}=\sqrt{p_{l,h}^2+m_\phi^2}$, where $p_l=\max(p_{\min},|p_i-Q_t|)$ and $p_h=\min(p_{\max},p_i+Q_t)$. The local momenta $p_{\min}$ and $p_{\max}$ correspond to the two endpoints of the momentum integral at infinity given in Appendix~\ref{app:profile}. We split the $Q_t$ integral at the points where the expressions for $p_l$ and $p_h$ change and use $48$-point Gauss--Legendre quadrature on each subinterval. The rate $R_i^N$ includes only final states in $\mathcal U$. We use Eq.~\eqref{eq:bins} for $i\ne j$, including transitions between $\mathcal U$ and $\mathcal B$. For $i,j\in\mathcal B$ we integrate the kernel directly, including the diagonal term responsible for angular redistribution at fixed energy. This prescription preserves detailed balance and gives $S^N_{ii}\geq0$ for all the groups considered.

As a check of the normalization of $b_{ij}$, we compare the sum over the two scalar energies in Eq.~\eqref{eq:tagged} with the invariant-mass integral in Eq.~\eqref{eq:dark-production-emissivity-scaling}. Using $48$ momentum groups at $T=30\,\mathrm{MeV}$, $n_B=1.2\times10^{38}\,\mathrm{cm}^{-3}$ and $Y_p=0.50$, we find agreement within $0.3\%$ for $m_\phi=0$, $1$, $10$ and $100\,\mathrm{MeV}$.

For the free Fermi gas considered in Sec.~\ref{sec:inputs}, we take $f_a^N(\bm p)=[\exp(\bm p^2/(2m_NT)-\eta_a)+1]^{-1}$, where $\eta_a$ is determined by $n_a$ in each shell. For each final-state nucleon of species $a$, we further include a Pauli blocking factor $1-f_a^N$~\cite{Dev:2021kje,Hardy:2024gwy}. The response function for elastic scattering is then given by
\begin{align}
 S_N(Q_t,\nu)=2\sum_{a=p,n}\int\frac{\dd^3\bm p}{(2\pi)^3}
f_a^N(\bm p)\big[1-f_a^N(\bm p+\bm Q_t)\big]\,2\pi
\delta\left(\nu-\frac{2\bm p\cdot\bm Q_t+\bm Q_t^2}{2m_N}\right).
 \label{eq:fd-response}
\end{align}
We integrate over the final scalar energy numerically at fixed $Q_t$ and use Eq.~\eqref{eq:elastic-diag} for $i=j\in\mathcal U$. In the dilute limit, Eq.~\eqref{eq:fd-response} reduces to Eq.~\eqref{eq:mb-response}.

For the decay $\phi\to X$, we have $a_i^X=w_i(m_\phi/E_i)\Gamma_X^0\mathcal D_X$, where $\Gamma_X^0$ denotes the partial width in vacuum and $\mathcal D_X$ is the average of the final-state statistical factors over the decay angle. Following Refs.~\cite{Dev:2020eam,Joseph:2026nut,Winkler:2018qyg}, we use the tree-level chiral amplitudes with the physical pion masses for $\pi^0\pi^0$ and $\pi^+\pi^-$ and include the fermion and $W$ loops for $\gamma\gamma$, treating the light quarks as free. We neglect medium corrections to the dispersion relations.

For $\ell^+\ell^-$ and $\gamma\gamma$, the factors to be averaged are $(1-f_{\ell^-})(1-f_{\ell^+})$ and $(1+f_{\gamma,1})(1+f_{\gamma,2})$, respectively. We use Fermi--Dirac distributions for $\ell=e,\mu$ and the Planck distribution for photons. We take $\mu_\mu=0$ and determine $\mu_e$ from charge neutrality. Neglecting the electron mass, we have $\mu_e^3+\pi^2T^2\mu_e=3\pi^2Y_p n_B$. For both pion channels we have $\mathcal D_X=1$. Combining the above contributions, we obtain $a_i=a_i^{(1)}+a_i^{e^+e^-}+a_i^{\mu^+\mu^-}+a_i^{\gamma\gamma}$ and $a_i^\pi=a_i^{\pi^0\pi^0}+a_i^{\pi^+\pi^-}$.

For the checks in Sec.~\ref{sec:inputs}, we obtain the amplitudes for $\phi\phi\to\mu^+\mu^-,\pi\pi$ from the corresponding decay amplitudes by replacing $m_\phi^2$ by $s$ and $\sin\theta$ by $-\gpair/m_h^2$. We include Pauli blocking of the muons and use detailed balance for $\mu^+\mu^-\to\phi\phi$. In the absence of thermal pions, $\phi\phi\to\pi\pi$ contributes only to absorption.

\section{Stellar metric and gravitationally bound scalars}\label{app:gravity}

To determine the metric functions in Eq.~\eqref{eq:geometry}, we approximate the energy density by the mass density $\rho$ in Fig.~\ref{fig:profile} and neglect the pressure contribution to the lapse function $\alpha$. We then have
\begin{align}
 M(r)&=4\pi\int_0^r\dd r'\,r'^2\rho(r'),&
 X(r)&=\left(1-\frac{2GM(r)}r\right)^{-1/2},\nonumber\\
 \frac{\dd\ln\alpha}{\dd r}&=\frac{GM(r)}{r^2}X^2(r),&
 \alpha(R_c)&=X^{-1}(R_c).
 \label{eq:lapse}
\end{align}
For $r>R_c$, $M(r)=M(R_c)$ and $\alpha=X^{-1}$. Along a trajectory of given $E_\infty$ and $l$, we have
\begin{align}
 \frac{\dd r}{\dd\ell}=\frac{\mu}{X},\qquad
 \mu^2=1-\frac{l^2}{r^2p^2},\qquad p^2=\frac{E_\infty^2}{\alpha^2}-m_\phi^2 .
 \label{eq:ray}
\end{align}
For a bound scalar moving outwards at $R_c$, $r_t$ is the first zero of $p^2-l^2/r^2$ outside $R_c$. The time between the two crossings of $R_c$, measured at infinity, is
\begin{align}
 \Delta t=2\int_{R_c}^{r_t}\dd r\,
 \frac{X E_\infty}{\alpha^2\sqrt{p^2-l^2/r^2}} .
 \label{eq:time}
\end{align}
For a radial trajectory, $\Delta t=1\,\mathrm{s}$ corresponds to $1-E_\infty/m_\phi\simeq6.1\times10^{-4}$. For even smaller binding energies, the stellar profile can change appreciably before the scalar returns.

To estimate the contribution of these weakly bound scalars, we subdivide the four energy intervals closest to $E_\infty=m_\phi$ in the calculation of Appendix~\ref{app:profile}. We split the last interval at the energy corresponding to $\Delta t=1\,\mathrm{s}$ for a radial trajectory. Each of the five resulting intervals is divided into $16$ parts, equally spaced in $\sqrt{1-E_\infty/m_\phi}$ in the last interval and in $E_\infty$ otherwise. For $m_\phi=200\,\mathrm{MeV}$, $\smix=3.2\times10^{-7}$ and $|\gpair|=0.50\,\mathrm{GeV}$, the net luminosity of bound scalars increases from $2.27\times10^{-5}\Lcrit$ to $3.43\times10^{-4}\Lcrit$ when we increase the number of bound energy groups from $32$ to $108$. Despite this large relative change in the bound component, the total luminosity changes by only $0.005\%$.

As a separate check, we omit the incoming flux for $\Delta t>1\,\mathrm{s}$ both at $R_c$ and in the net luminosity at $R_f$. For the two examples at vanishing mixing in Sec.~\ref{sec:fixedg}, with $m_\phi=135$ and $82\,\mathrm{MeV}$, the luminosity decreases by $2.7\times10^{-4}\Lcrit$ and $2.3\times10^{-4}\Lcrit$, respectively. The increase in the flux of bound scalars is largely compensated by the decrease in that of unbound ones. This check concerns the return time of a single orbit. For a scalar undergoing many passages through the star, the time to reach a stationary distribution can be considerably longer.

For unbound scalars, we have also replaced $\tau_{cf}(E_\infty,0)$ in Eq.~\eqref{eq:net-weight} by $\tau_{cf}(E_\infty,l)$ for each trajectory. At seven points with $m_\phi=200$, $220$ and $250\,\mathrm{MeV}$, the total luminosity decreases by at most $1.2\%$.

In the local approximation of Sec.~\ref{sec:fixedg}, we neglect the streaming term for the bound scalars and solve $\int_{-1}^1\dd\mu\,C_i[f]=0$ in each shell with $f_i=J_i$ for $i\in\mathcal B$.

\section{Numerical solution of the transport equation}\label{app:profile}

We solve Eq.~\eqref{eq:transport-all} by the Feautrier method~\cite{Feautrier:1964,Schinder:1989,Burrows:2000xsm,Thompson:2002mw}. For fixed angular moments $J_j^{(n)}$, we write $C_i/v_i=j_i-\kappa_i f_i$. The angular dependence of elastic scattering enters the source $j_i$ and, through the Bose factors, also the effective opacity $\kappa_i$. We denote the even and odd parts of each coefficient under $\mu\to-\mu$ by the subscripts $+$ and $-$, respectively. For the outward and inward distributions $f_i^\pm$ along the same trajectory, we define $U_i=(f_i^++f_i^-)/2$ and $V_i=(f_i^+-f_i^-)/2$. Adding and subtracting the two transport equations, we obtain
\begin{align}
 \frac{\dd U_i}{\dd\ell}&=j_{i,-}-\kappa_{i,+} V_i-\kappa_{i,-} U_i,\qquad
 \frac{\dd V_i}{\dd\ell}=j_{i,+}-\kappa_{i,+} U_i-\kappa_{i,-} V_i ,
 \label{eq:feautrier}
\end{align}
where $\ell$ increases outwards. At an interior turning point the two distributions coincide, i.e., $V_i=0$. At $R_c$ we have $V_i=U_i$ for unbound scalars and $V_i=U_i\tanh\tau_{ct}$ for returning scalars by Eq.~\eqref{eq:return}.

We divide the radial intervals $[0,6]$, $[6,12]$, $[12,20]$ and $[20,30]\,\mathrm{km}$ into $12$, $16$, $32$ and $12$ shells of equal width within each interval, giving $72$ shells in total. We interpolate $T$ and $\ln\rho$ with cubic Hermite polynomials and evaluate $U_i$ at shell centers and $V_i$ at shell boundaries.

For unbound scalars, we integrate over $p_\infty=\sqrt{E_\infty^2-m_\phi^2}$ from zero to $625\,\mathrm{MeV}$ using $96$ Gauss--Legendre points ($24$ for Fig.~\ref{fig:single}). For bound scalars, we use the midpoints of $32$ equal intervals in $E_\infty$ between $m_\phi\alpha(0)$ and $m_\phi$. Only groups with $E_\infty>m_\phi\alpha(r)$ contribute at radius $r$.

For each unbound group we choose three rays with turning points in each shell. For bound scalars, zero and the ordered values of $r^2p_i^2$ at shell centers delimit the intervals in $l^2$. We average the path length over each interval and evaluate $\tau_{ct}$ at its midpoint for rays reaching $R_c$. In each shell the angular weight of each ray gives the width of the corresponding interval in $|\mu|$. Using the same averages of $P_n$ over these intervals in $J_i^{(n)}$ and Eq.~\eqref{eq:elastic-angular} preserves scalar number in scattering.

After each solution of Eq.~\eqref{eq:feautrier} we update the moments of both populations, combining successive iterates to accelerate convergence~\cite{Anderson:1965}. For $\gpair\ne0$, the relative difference between the input and output moments in a weighted norm is required to be below $10^{-7}$ ($10^{-9}$ for $\smix>3\times10^{-6}$). We also check Eq.~\eqref{eq:volume} against the net luminosity at $R_c$ for each population.

For the nuclear phase-space integrals in Appendix~\ref{app:numerics}, we use a quasi-Monte Carlo method based on a Sobol sequence~\cite{Sobol:1967,Virtanen:2019joe}. The points of this sequence cover the unit hypercube more uniformly than independent random points. We map their coordinates to the nucleon momenta and angles. We average the rates over two independently randomized (scrambled) sets of $1024$ points each, except for Fig.~\ref{fig:single}, where we use one set.

\paragraph{Determination of the cooling bounds.}
For radial escape in Fig.~\ref{fig:single}(c), we average the inverse bremsstrahlung opacity with weight $E^3/(\exp(E/T)-1)$ and evaluate decays at the emitted energy. For the sum of surface and volume emission, we take the radius at which the outward optical depth for inverse bremsstrahlung is $2/3$, with weight $E^2p/(\exp(E/T)-1)$ at the emission radius. We average the decay optical depth for surface emission and retain its energy dependence outside this radius.

For Figs.~\ref{fig:unmixed}--\ref{fig:fixedmix} and~\ref{fig:static}(a), we fix $m_\phi$ and one coupling and vary the other up to $\smix=3.2\times10^{-4}$ or $|\gpair|=2.50\,\mathrm{GeV}$. We search for a single excluded interval in each scan, checking the luminosity at vanishing coupling and near its maximum. At each finite crossing we find $|L_\phi^\infty(R_f)/\Lcrit-1|<10^{-4}$. To check the interpolation in Figs.~\ref{fig:unmixed}--\ref{fig:fixedmix}, we omit one interior mass point at a time. Away from the axes and the ends of the contours, we reproduce $469$ of $496$ boundary values within $1.3\%$, with a maximum deviation of $5.5\%$ (see the supplementary material).

\paragraph{Numerical convergence.}
For $\gpair=0$, the boundaries in Figs.~\ref{fig:single} and~\ref{fig:fixedg} agree within $0.13\%$ at the $29$ common masses. For $m_\phi=200\,\mathrm{MeV}$ and $|\gpair|=0.50\,\mathrm{GeV}$, increasing the number of unbound momentum groups from $96$ to $128$ changes either boundary in Eq.~\eqref{eq:200-window} by less than $0.03\%$. Doubling the number of shells or the number of rays per shell changes them by less than $0.1\%$ and $0.003\%$, respectively. For the bound energy groups, see Appendix~\ref{app:gravity}.

Near the cooling limit, $\smix_{\min}$ is more sensitive to the nuclear integrals. The bars in Fig.~\ref{fig:static}(b) and (c) give the spread obtained with four independent sets of $4096$ points each. At $7\,\mathrm{MeV}$ we find $\smix_{\min}=(4.71$--$5.16)\times10^{-9}$ without the static term and $(2.64$--$3.36)\times10^{-9}$ with it. At $170\,\mathrm{MeV}$ both maxima in Fig.~\ref{fig:static}(d) remain above $\Lcrit$ when we double the number of shells from $72$ to $144$.

We use the Feautrier method to obtain our reference cooling bounds.\footnote{At $(m_\phi,\smix,|\gpair|)=(300\,\mathrm{MeV},10^{-5},2.50\,\mathrm{GeV})$ we integrate Eq.~\eqref{eq:transport-all} with constant $j_i$ and $\kappa_i$ in each shell to avoid a spurious negative flux of bound scalars at $R_c$. Both methods give $L_\phi^\infty(R_f)<3\times10^{-34}\Lcrit$.}

\paragraph{Relativistic rates.}
For the checks in Sec.~\ref{sec:inputs}, we use Eqs.~\eqref{eq:SN-relativistic-amplitudes} and~\eqref{eq:pair-map} with relativistic phase space and $f_a^N\propto\exp(-E_N/T)$ at fixed $n_a$, where $E_N=\sqrt{m_N^2+\bm p^2}$. For pair absorption we tabulate the rate in $T$, $\Omega$ and $|\bm K|/\Omega$ using two independent sets of $2048$ points for the nuclear integrals and $12$ Gauss--Legendre points for the angular average. For $\sin\theta=0$ and $|\gpair|=0.50\,\mathrm{GeV}$, we obtain $L_\phi^\infty(R_f)/\Lcrit=1.053$, $1.015$ and $0.979$ at $99$, $100$ and $101\,\mathrm{MeV}$, respectively. The nonrelativistic rate on the same grid gives $1.230$ at $100\,\mathrm{MeV}$, compared with $1.231$ by direct integration.

For $\phi N\to\phi N$, the spin-averaged squared amplitude in Eq.~\eqref{eq:dark-double-contact-scattering} is $C_N^2(4m_N^2+\Delta)$, where $\Delta=Q_t^2-\nu^2>0$. Integrating over the nucleon momentum, we find in place of Eq.~\eqref{eq:mb-response}
\begin{align}
 S_N^{\rm rel}(Q_t,\nu)&=\frac{\pi n_B}{Q_t K_2(m_N/T)}
 \left(1+\frac{\Delta}{4m_N^2}\right)e^{-E_{\min}/T},\qquad
 E_{\min}=\frac12\left(Q_t\sqrt{1+\frac{4m_N^2}{\Delta}}-\nu\right),
 \label{eq:rel-elastic}
\end{align}
where $K_2$ is the modified Bessel function of the second kind and $E_{\min}$ is the minimum initial nucleon energy. We use $S_N^{\rm rel}$ in Eqs.~\eqref{eq:bins} and~\eqref{eq:elastic-moments}, with $48$ Gauss--Legendre points in $Q_t$, including for $i=j$. For $m_\phi=200\,\mathrm{MeV}$, $\smix=3\times10^{-6}$ and $|\gpair|=0.50\,\mathrm{GeV}$, replacing only the single-scalar bremsstrahlung and elastic scattering rates by the relativistic ones increases the luminosity from $0.934\,\Lcrit$ to $1.134\,\Lcrit$. Thus the exclusion of this point depends on the rates, although the relative shift of $\smix_{\max}$ due to $\gpair$ changes little.

\paragraph{Angular dependence of the collision kernels.}
For $m_\phi=200\,\mathrm{MeV}$, $\smix=3\times10^{-6}$ and $|\gpair|=0.50\,\mathrm{GeV}$, we obtain $L_\phi^\infty(R_f)/\Lcrit=0.7510$, $0.9318$, $0.9341$ and $0.9340$ for $n_{\max}=0$, $1$, $2$ and $4$, respectively. Thus the $n=1$ term accounts for most of the change. Increasing $n_{\max}$ from $4$ to $8$, we find relative changes below $3\times10^{-6}$ in the luminosity at eight points covering the free-streaming and trapping regimes (see the supplementary material) and below $10^{-5}$ in both boundaries for $|\gpair|=0.50\,\mathrm{GeV}$ in Eq.~\eqref{eq:200-window}.

Truncating the Legendre expansion can give $j_i<0$ in some directions. At the eight points considered, the angular integral of the negative part of $j_i$, summed over shells and groups, is less than $3\times10^{-11}$ of the corresponding integral of $|j_{i,+}|$ for $n_{\max}=4$. The analogous fraction for $f_i$ is below $2\times10^{-8}$.

For $NN\leftrightarrow NN\phi\phi$, we have also expanded the pair kernel in Legendre polynomials of the cosine of the angle between the two scalars, as in Eq.~\eqref{eq:elastic-angular}. Keeping terms through $n=4$ instead of the angular average alone changes the luminosity by less than $0.003\%$ at six points with $m_\phi=10$ and $100\,\mathrm{MeV}$. We keep $n_{\max}=4$ for $\phi N\to\phi N$ in both calculations. The results of these checks are given in the supplementary material.

\paragraph{Comparison with \texttt{SedonuGR}.}
After completing the main part of this work, we adapted the Monte Carlo routines of \href{https://github.com/RichersGroup/SedonuGR/tree/aedc5630d1ebb696818d5371d27cf3a129d1d346}{\texttt{SedonuGR}}~\cite{Richers:2015lma,Richers:2017awc,Richers:2020ntq} to the transport of massive scalars. We used the modified code only to cross-check our results at the eight points in Table~\ref{tab:mc}. Both calculations use the same stellar profile, energy groups, angle-integrated rates and boundary conditions. In the Monte Carlo calculation, we determine the scalar distribution independently from the weighted path lengths of the packets, each representing a collection of scalars. The comparison thus tests the solution of the transport equation for given collision kernels.

For $\phi N\to\phi N$, we sample the final energy group $j$ with probability $S^N_{ij}/\sum_k S^N_{ik}$. For fixed $i$ and $j$, we sample $Q_t$ between $|p_i-p_j|$ and $p_i+p_j$ with probability density proportional to $Q_t S_N(Q_t,E_i-E_j)$ and choose the azimuthal angle uniformly. We thus sample the scattering angle directly, using the moments up to $n=4$ only for the Bose enhancement in scattering.

For bound scalars, we weight the returning packets by $e^{-2\tau_{ct}}$ and use Eq.~\eqref{eq:net-weight} for the net flux at $R_f$. For a small optical depth $D$ over one orbital period, we sum over successive passages without a collision, giving the factor $1/(1-e^{-D})$.

\begin{table}[!htb]
\centering\small
\renewcommand{\arraystretch}{1.07}
\setlength{\tabcolsep}{3.5pt}
\begin{tabular}{@{}ccccccc@{}}
\toprule
& & & \multicolumn{2}{c}{Bound scalars} & \multicolumn{2}{c}{Total}\\
\cmidrule(lr){4-5}\cmidrule(l){6-7}
$m_\phi$ & $\smix$ & $|\gpair|$ & Feautrier & \texttt{SedonuGR} & Feautrier & \texttt{SedonuGR}\\
\midrule
$10$ & $0$ & $0.12297$ & $0$ & $0$ & $0.99996$ & $0.99994\pm0.00015$\\
$100$ & $0$ & $0.50$ & $0$ & $0$ & $1.23067$ & $1.23013\pm0.00050$\\
\midrule
$170$ & $4.285\times10^{-7}$ & $1.17$ & $4.96\times10^{-5}$ & $(4.72\pm0.24)\times10^{-5}$ & $1.0583$ & $1.0492\pm0.0078$\\
$200$ & $3.2\times10^{-7}$ & $0$ & $4.950\times10^{-5}$ & $(4.953\pm0.018)\times10^{-5}$ & $1.19991$ & $1.20034\pm0.00075$\\
$200$ & $3.2\times10^{-7}$ & $0.50$ & $2.27\times10^{-5}$ & $(2.44\pm0.18)\times10^{-5}$ & $1.3558$ & $1.3574\pm0.0013$\\
$200$ & $3\times10^{-6}$ & $0.50$ & $7.45\times10^{-4}$ & $(7.74\pm0.25)\times10^{-4}$ & $0.9340$ & $0.9396\pm0.0036$\\
\midrule
$220$ & $10^{-6}$ & $0$ & $0.12895$ & $0.12843\pm0.00041$ & $3.4459$ & $3.4490\pm0.0021$\\
$220$ & $10^{-6}$ & $0.50$ & $0.07780$ & $0.07804\pm0.00044$ & $1.5747$ & $1.5823\pm0.0023$\\
\bottomrule
\end{tabular}
\caption{Net luminosity of bound scalars and total scalar luminosity at $R_f$, both in units of $\Lcrit$, obtained with the Feautrier method and the modified \texttt{SedonuGR} code. We give $m_\phi$ in MeV and $|\gpair|$ in GeV. Both calculations use $72$ radial shells, $96$ unbound momentum groups and $32$ bound energy groups. We quote the standard error of the mean over $16$ independent Monte Carlo runs at fixed resolution.}
\label{tab:mc}
\end{table}
\FloatBarrier

For the eight points in Table~\ref{tab:mc}, the total luminosities differ by at most $0.86\%$. In particular, both calculations give $L_\phi^\infty(R_f)>\Lcrit$ at the point near the maximum in Fig.~\ref{fig:static}(d). For $m_\phi=220\,\mathrm{MeV}$, $\smix=10^{-6}$ and $|\gpair|=0.50\,\mathrm{GeV}$, the difference is $0.48\%$, corresponding to $3.3$ times the Monte Carlo statistical error. With $144$ shells, the Feautrier method gives $1.5802\,\Lcrit$ and \texttt{SedonuGR} gives $(1.5851\pm0.0025)\,\Lcrit$, reducing the difference to $0.31\%$.

\bibliography{references}

@article{Kamiokande-II:1987idp,
    author = "Hirata, K. and others",
    editor = "Wali, K. C.",
    collaboration = "Kamiokande-II",
    title = "{Observation of a Neutrino Burst from the Supernova SN 1987a}",
    reportNumber = "UT-ICEPP-87-01, UPR-142E",
    doi = "10.1103/PhysRevLett.58.1490",
    journal = "Phys. Rev. Lett.",
    volume = "58",
    pages = "1490--1493",
    year = "1987"
}

@article{Bionta:1987qt,
    author = "Bionta, R. M. and others",
    title = "{Observation of a Neutrino Burst in Coincidence with Supernova SN 1987a in the Large Magellanic Cloud}",
    reportNumber = "UCI-NEUTRINO-87-10",
    doi = "10.1103/PhysRevLett.58.1494",
    journal = "Phys. Rev. Lett.",
    volume = "58",
    pages = "1494",
    year = "1987"
}

@article{Raffelt:1999tx,
    author = "Raffelt, Georg G.",
    title = "{Particle physics from stars}",
    eprint = "hep-ph/9903472",
    archivePrefix = "arXiv",
    doi = "10.1146/annurev.nucl.49.1.163",
    journal = "Ann. Rev. Nucl. Part. Sci.",
    volume = "49",
    pages = "163--216",
    year = "1999"
}

@article{Fiorillo:2023frv,
    author = "Fiorillo, Damiano F. G. and Heinlein, Malte and Janka, Hans-Thomas and Raffelt, Georg and Vitagliano, Edoardo and Bollig, Robert",
    title = "{Supernova simulations confront SN 1987A neutrinos}",
    eprint = "2308.01403",
    archivePrefix = "arXiv",
    primaryClass = "astro-ph.HE",
    doi = "10.1103/PhysRevD.108.083040",
    journal = "Phys. Rev. D",
    volume = "108",
    number = "8",
    pages = "083040",
    year = "2023"
}

@article{Dev:2020eam,
    author = "Dev, P. S. Bhupal and Mohapatra, Rabindra N. and Zhang, Yongchao",
    title = "{Revisiting supernova constraints on a light CP-even scalar}",
    eprint = "2005.00490",
    archivePrefix = "arXiv",
    primaryClass = "hep-ph",
    doi = "10.1088/1475-7516/2020/08/003",
    journal = "JCAP",
    volume = "08",
    pages = "003",
    year = "2020",
    note = "[Erratum: JCAP 11, E01 (2020)]"
}

@article{Dev:2021kje,
    author = "Dev, P. S. Bhupal and Fortin, Jean-Fran{\c{c}}ois and Harris, Steven P. and Sinha, Kuver and Zhang, Yongchao",
    title = "{Light scalars in neutron star mergers}",
    eprint = "2111.05852",
    archivePrefix = "arXiv",
    primaryClass = "hep-ph",
    reportNumber = "INT-PUB-21-024",
    doi = "10.1088/1475-7516/2022/01/006",
    journal = "JCAP",
    volume = "01",
    number = "01",
    pages = "006",
    year = "2022"
}

@article{Balaji:2022noj,
    author = "Balaji, Shyam and Dev, P. S. Bhupal and Silk, Joseph and Zhang, Yongchao",
    title = "{Improved stellar limits on a light CP-even scalar}",
    eprint = "2205.01669",
    archivePrefix = "arXiv",
    primaryClass = "hep-ph",
    doi = "10.1088/1475-7516/2022/12/024",
    journal = "JCAP",
    volume = "12",
    pages = "024",
    year = "2022"
}

@article{Joseph:2026nut,
    author = "Joseph, Melissa and Liebersbach, Samuel and Madathil, Anirudhan A. and Marques-Tavares, Gustavo",
    title = "{Improved supernova bounds on CP-even scalars: cooling and decay constraints}",
    eprint = "2603.04513",
    archivePrefix = "arXiv",
    primaryClass = "hep-ph",
    month = "3",
    year = "2026"
}

@article{Hardy:2024gwy,
    author = "Hardy, Edward and Sokolov, Anton and Stubbs, Henry",
    title = "{Supernova bounds on new scalars from resonant and soft emission}",
    eprint = "2410.17347",
    archivePrefix = "arXiv",
    primaryClass = "hep-ph",
    doi = "10.1007/JHEP04(2025)013",
    journal = "JHEP",
    volume = "04",
    pages = "013",
    year = "2025"
}

@article{DeRocco:2019jti,
    author = "DeRocco, William and Graham, Peter W. and Kasen, Daniel and Marques-Tavares, Gustavo and Rajendran, Surjeet",
    title = "{Supernova signals of light dark matter}",
    eprint = "1905.09284",
    archivePrefix = "arXiv",
    primaryClass = "hep-ph",
    doi = "10.1103/PhysRevD.100.075018",
    journal = "Phys. Rev. D",
    volume = "100",
    number = "7",
    pages = "075018",
    year = "2019"
}

@article{Newstead:2026vjq,
    author = "Newstead, Jayden L.",
    title = "{Supernova 1987A strongly constrains light dark matter-nucleon scattering}",
    eprint = "2612.01000",
    archivePrefix = "arXiv",
    primaryClass = "hep-ph",
    month = "12",
    year = "2026"
}

@article{Shifman:1978zn,
    author = "Shifman, Mikhail A. and Vainshtein, A. I. and Zakharov, Valentin I.",
    title = "{Remarks on Higgs Boson Interactions with Nucleons}",
    reportNumber = "ITEP-22-1978",
    doi = "10.1016/0370-2693(78)90481-1",
    journal = "Phys. Lett. B",
    volume = "78",
    pages = "443--446",
    year = "1978"
}

@article{Winkler:2018qyg,
    author = "Winkler, Martin Wolfgang",
    title = "{Decay and detection of a light scalar boson mixing with the Higgs boson}",
    eprint = "1809.01876",
    archivePrefix = "arXiv",
    primaryClass = "hep-ph",
    reportNumber = "NORDITA-2018-087",
    doi = "10.1103/PhysRevD.99.015018",
    journal = "Phys. Rev. D",
    volume = "99",
    number = "1",
    pages = "015018",
    year = "2019"
}

@article{Hoferichter:2015ipa,
    author = "Hoferichter, Martin and Klos, Philipp and Schwenk, Achim",
    title = "{Chiral power counting of one- and two-body currents in direct detection of dark matter}",
    eprint = "1503.04811",
    archivePrefix = "arXiv",
    primaryClass = "hep-ph",
    doi = "10.1016/j.physletb.2015.05.041",
    journal = "Phys. Lett. B",
    volume = "746",
    pages = "410--416",
    year = "2015"
}

@article{Chang:2016ntp,
    author = "Chang, Jae Hyeok and Essig, Rouven and McDermott, Samuel D.",
    title = "{Revisiting Supernova 1987A Constraints on Dark Photons}",
    eprint = "1611.03864",
    archivePrefix = "arXiv",
    primaryClass = "hep-ph",
    reportNumber = "YITP-SB-16-44",
    doi = "10.1007/JHEP01(2017)107",
    journal = "JHEP",
    volume = "01",
    pages = "107",
    year = "2017"
}

@article{Hannestad:1997gc,
    author = "Hannestad, Steen and Raffelt, Georg",
    title = "{Supernova neutrino opacity from nucleon-nucleon Bremsstrahlung and related processes}",
    eprint = "astro-ph/9711132",
    archivePrefix = "arXiv",
    doi = "10.1086/306303",
    journal = "Astrophys. J.",
    volume = "507",
    pages = "339--352",
    year = "1998"
}

@article{Caputo:2022rca,
    author = "Caputo, Andrea and Raffelt, Georg and Vitagliano, Edoardo",
    title = "{Radiative transfer in stars by feebly interacting bosons}",
    eprint = "2204.11862",
    archivePrefix = "arXiv",
    primaryClass = "astro-ph.SR",
    doi = "10.1088/1475-7516/2022/08/045",
    journal = "JCAP",
    volume = "08",
    number = "08",
    pages = "045",
    year = "2022"
}

@article{Mezzacappa:2020oyq,
    author = "Mezzacappa, Anthony and Endeve, Eirik and Bronson Messer, O. E. and Bruenn, Stephen W.",
    title = "{Physical, numerical, and computational challenges of modeling neutrino transport in core-collapse supernovae}",
    eprint = "2010.09013",
    archivePrefix = "arXiv",
    primaryClass = "astro-ph.HE",
    doi = "10.1007/s41115-020-00010-8",
    journal = "Liv. Rev. Comput. Astrophys.",
    volume = "6",
    number = "1",
    pages = "4",
    year = "2020"
}

@article{ParticleDataGroup:2024cfk,
    author = "Navas, S. and others",
    collaboration = "Particle Data Group",
    title = "{Review of particle physics}",
    doi = "10.1103/PhysRevD.110.030001",
    journal = "Phys. Rev. D",
    volume = "110",
    number = "3",
    pages = "030001",
    year = "2024"
}

@article{ATLAS:2023tkt,
    author = "Aad, Georges and others",
    collaboration = "ATLAS",
    title = "{Combination of searches for invisible decays of the Higgs boson using 139 fb{\ensuremath{-}}1 of proton-proton collision data at s=13 TeV collected with the ATLAS experiment}",
    eprint = "2301.10731",
    archivePrefix = "arXiv",
    primaryClass = "hep-ex",
    reportNumber = "CERN-EP-2022-289",
    doi = "10.1016/j.physletb.2023.137963",
    journal = "Phys. Lett. B",
    volume = "842",
    pages = "137963",
    year = "2023"
}

@article{Hoferichter:2017olk,
    author = "Hoferichter, Martin and Klos, Philipp and Men{\'e}ndez, Javier and Schwenk, Achim",
    title = "{Improved limits for Higgs-portal dark matter from LHC searches}",
    eprint = "1708.02245",
    archivePrefix = "arXiv",
    primaryClass = "hep-ph",
    reportNumber = "INT-PUB-17-031",
    doi = "10.1103/PhysRevLett.119.181803",
    journal = "Phys. Rev. Lett.",
    volume = "119",
    number = "18",
    pages = "181803",
    year = "2017"
}

@article{Long:2010kt,
    author = "Long, Bingwei and Lensky, Vadim",
    title = "{Heavy-particle formalism with Foldy-Wouthuysen representation}",
    eprint = "1010.2738",
    archivePrefix = "arXiv",
    primaryClass = "hep-ph",
    reportNumber = "ECT*-10-07, ECT*-10-07",
    doi = "10.1103/PhysRevC.83.045206",
    journal = "Phys. Rev. C",
    volume = "83",
    pages = "045206",
    year = "2011"
}

@article{Zaikin:2004qt,
    author = "Zaikin, D. A. and Osipchuk, I. I.",
    title = "{Contact interaction in the nonrelativistic pion absorption operator}",
    eprint = "nucl-th/0406017",
    archivePrefix = "arXiv",
    month = "6",
    year = "2004"
}

@article{Heinemann:2019trx,
    author = "Heinemann, Beate and Nir, Yosef",
    title = "{The Higgs program and open questions in particle physics and cosmology}",
    eprint = "1905.00382",
    archivePrefix = "arXiv",
    primaryClass = "hep-ph",
    doi = "10.3367/UFNe.2019.05.038568",
    journal = "Usp. Fiz. Nauk",
    volume = "189",
    number = "9",
    pages = "985--996",
    year = "2019"
}

@article{CEPCStudyGroup:2025kmw,
    author = "Adhya, Souvik Priyam and others",
    collaboration = "CEPC Study Group",
    title = "{CEPC Technical Design Report - Reference Detector}",
    eprint = "2510.05260",
    archivePrefix = "arXiv",
    primaryClass = "hep-ex",
    reportNumber = "IHEP-CEPC-DR-2025-01, IHEP-EP-2025-01",
    month = "10",
    year = "2025"
}

@article{Kling:2022uzy,
    author = "Kling, Felix and Li, Shuailong and Song, Huayang and Su, Shufang and Su, Wei",
    title = "{Light Scalars at FASER}",
    eprint = "2212.06186",
    archivePrefix = "arXiv",
    primaryClass = "hep-ph",
    doi = "10.1007/JHEP08(2023)001",
    journal = "JHEP",
    volume = "08",
    pages = "001",
    year = "2023"
}

@article{Clarke:2013aya,
    author = "Clarke, Jackson D. and Foot, Robert and Volkas, Raymond R.",
    title = "{Phenomenology of a very light scalar (100 MeV {\ensuremath{<}} $m_h$ {\ensuremath{<}} 10 GeV) mixing with the SM Higgs}",
    eprint = "1310.8042",
    archivePrefix = "arXiv",
    primaryClass = "hep-ph",
    doi = "10.1007/JHEP02(2014)123",
    journal = "JHEP",
    volume = "02",
    pages = "123",
    year = "2014"
}

@article{Hardy:2016kme,
    author = "Hardy, Edward and Lasenby, Robert",
    title = "{Stellar cooling bounds on new light particles: plasma mixing effects}",
    eprint = "1611.05852",
    archivePrefix = "arXiv",
    primaryClass = "hep-ph",
    doi = "10.1007/JHEP02(2017)033",
    journal = "JHEP",
    volume = "02",
    pages = "033",
    year = "2017"
}

@article{Barger:2007im,
    author = "Barger, Vernon and Langacker, Paul and McCaskey, Mathew and Ramsey-Musolf, Michael J. and Shaughnessy, Gabe",
    title = "{LHC Phenomenology of an Extended Standard Model with a Real Scalar Singlet}",
    eprint = "0706.4311",
    archivePrefix = "arXiv",
    primaryClass = "hep-ph",
    reportNumber = "MAD-PH-07-1492",
    doi = "10.1103/PhysRevD.77.035005",
    journal = "Phys. Rev. D",
    volume = "77",
    pages = "035005",
    year = "2008"
}

@article{Burgess:2000yq,
    author = "Burgess, C. P. and Pospelov, Maxim and ter Veldhuis, Tonnis",
    title = "{The Minimal model of nonbaryonic dark matter: A Singlet scalar}",
    eprint = "hep-ph/0011335",
    archivePrefix = "arXiv",
    reportNumber = "TPI-MINN-00-46, UMN-TH-1922-00, MCGILL-00-31, IASSNS-HEP-00-83",
    doi = "10.1016/S0550-3213(01)00513-2",
    journal = "Nucl. Phys. B",
    volume = "619",
    pages = "709--728",
    year = "2001"
}

@article{Bauer:2020nld,
    author = "Bauer, Martin and Foldenauer, Patrick and Reimitz, Peter and Plehn, Tilman",
    title = "{Light Dark Matter Annihilation and Scattering in LHC Detectors}",
    eprint = "2005.13551",
    archivePrefix = "arXiv",
    primaryClass = "hep-ph",
    reportNumber = "IPPP/20/21",
    doi = "10.21468/SciPostPhys.10.2.030",
    journal = "SciPost Phys.",
    volume = "10",
    number = "2",
    pages = "030",
    year = "2021"
}

@article{Olive:2007aj,
    author = "Olive, Keith A. and Pospelov, Maxim",
    title = "{Environmental dependence of masses and coupling constants}",
    eprint = "0709.3825",
    archivePrefix = "arXiv",
    primaryClass = "hep-ph",
    reportNumber = "UVIC-TH-07-12, UMN-TH-2618-07, FTPI-MINN-07-28",
    doi = "10.1103/PhysRevD.77.043524",
    journal = "Phys. Rev. D",
    volume = "77",
    pages = "043524",
    year = "2008"
}

@article{McDonald:1993ex,
    author = "McDonald, John",
    title = "{Gauge singlet scalars as cold dark matter}",
    eprint = "hep-ph/0702143",
    archivePrefix = "arXiv",
    reportNumber = "IFM-13-93",
    doi = "10.1103/PhysRevD.50.3637",
    journal = "Phys. Rev. D",
    volume = "50",
    pages = "3637--3649",
    year = "1994"
}

@article{Raffelt:1987yt,
    author = "Raffelt, Georg and Seckel, David",
    title = "{Bounds on Exotic Particle Interactions from SN 1987a}",
    reportNumber = "SCIPP-87/107",
    doi = "10.1103/PhysRevLett.60.1793",
    journal = "Phys. Rev. Lett.",
    volume = "60",
    pages = "1793",
    year = "1988"
}

@article{Turner:1987by,
    author = "Turner, Michael S.",
    title = "{Axions from SN 1987a}",
    reportNumber = "FERMILAB-PUB-87-202-A",
    doi = "10.1103/PhysRevLett.60.1797",
    journal = "Phys. Rev. Lett.",
    volume = "60",
    pages = "1797",
    year = "1988"
}

@article{Bruenn:1985en,
    author = "Bruenn, Stephen W.",
    title = "{Stellar core collapse: Numerical model and infall epoch}",
    doi = "10.1086/191056",
    journal = "Astrophys. J. Suppl.",
    volume = "58",
    pages = "771--841",
    year = "1985"
}

@article{Raffelt:1993ix,
    author = "Raffelt, Georg and Seckel, David",
    title = "{A selfconsistent approach to neutral current processes in supernova cores}",
    eprint = "astro-ph/9312019",
    archivePrefix = "arXiv",
    reportNumber = "MPI-PH-93-90, BA-93-43",
    doi = "10.1103/PhysRevD.52.1780",
    journal = "Phys. Rev. D",
    volume = "52",
    pages = "1780--1799",
    year = "1995"
}

@article{Rampp:2002bq,
    author = "Rampp, Markus and Janka, H. Thomas",
    title = "{Radiation hydrodynamics with neutrinos: Variable Eddington factor method for core collapse supernova simulations}",
    eprint = "astro-ph/0203101",
    archivePrefix = "arXiv",
    reportNumber = "MPA1400E",
    doi = "10.1051/0004-6361:20021398",
    journal = "Astron. Astrophys.",
    volume = "396",
    pages = "361",
    year = "2002"
}

@article{Burrows:2000xsm,
    author = "Burrows, Adam and Young, Timothy and Young, T. and Pinto, Philip and Eastman, Ron and Thompson, Todd and Thompson, T. A.",
    title = "{A new algorithm for supernova neutrino transport and some applications}",
    eprint = "astro-ph/9905132",
    archivePrefix = "arXiv",
    reportNumber = "STEWARD-1520",
    doi = "10.1086/309244",
    journal = "Astrophys. J.",
    volume = "539",
    number = "2",
    pages = "865--887",
    year = "2000"
}

@article{Thompson:2002mw,
    author = "Thompson, Todd A. and Burrows, Adam and Pinto, Philip A.",
    title = "{Shock breakout in core-collapse supernovae and its neutrino signature}",
    eprint = "astro-ph/0211194",
    archivePrefix = "arXiv",
    doi = "10.1086/375701",
    journal = "Astrophys. J.",
    volume = "592",
    pages = "434",
    year = "2003"
}

@article{Donoghue:1990xh,
    author = "Donoghue, John F. and Gasser, J. and Leutwyler, H.",
    title = "{The Decay of a Light Higgs Boson}",
    reportNumber = "CERN-TH-5644/90, BUTP-89-06",
    doi = "10.1016/0550-3213(90)90474-R",
    journal = "Nucl. Phys. B",
    volume = "343",
    pages = "341--368",
    year = "1990"
}

@article{Friman:1979ecl,
    author = "Friman, B. L. and Maxwell, O. V.",
    title = "{Neutron Star Neutrino Emissivities}",
    doi = "10.1086/157313",
    journal = "Astrophys. J.",
    volume = "232",
    pages = "541--557",
    year = "1979"
}

@article{Ishizuka:1989ts,
    author = "Ishizuka, N. and Yoshimura, M.",
    title = "{Axion and Dilaton Emissivity From Nascent Neutron Stars}",
    reportNumber = "TU-89-349",
    doi = "10.1143/PTP.84.233",
    journal = "Prog. Theor. Phys.",
    volume = "84",
    pages = "233--250",
    year = "1990"
}

@article{Arndt:2002yg,
    author = "Arndt, Daniel and Fox, Patrick J.",
    title = "{Saxion emission from SN1987A}",
    eprint = "hep-ph/0207098",
    archivePrefix = "arXiv",
    reportNumber = "UW-PT-02-11, NT-UW-02-0014, NT@UW-02-0014",
    doi = "10.1088/1126-6708/2003/02/036",
    journal = "JHEP",
    volume = "02",
    pages = "036",
    year = "2003"
}

@article{Brinkmann:1988vi,
    author = "Brinkmann, Ralf Peter and Turner, Michael S.",
    title = "{Numerical Rates for Nucleon-Nucleon Axion Bremsstrahlung}",
    reportNumber = "FERMILAB-PUB-88-029-A",
    doi = "10.1103/PhysRevD.38.2338",
    journal = "Phys. Rev. D",
    volume = "38",
    pages = "2338",
    year = "1988"
}

@article{Hanhart:2000ae,
    author = "Hanhart, Christoph and Phillips, Daniel R. and Reddy, Sanjay",
    title = "{Neutrino and axion emissivities of neutron stars from nucleon-nucleon scattering data}",
    eprint = "astro-ph/0003445",
    archivePrefix = "arXiv",
    reportNumber = "NT-UW-00-05, DOE-ER-40561-90",
    doi = "10.1016/S0370-2693(00)01382-4",
    journal = "Phys. Lett. B",
    volume = "499",
    pages = "9--15",
    year = "2001"
}

@article{Carenza:2019pxu,
    author = "Carenza, Pierluca and Fischer, Tobias and Giannotti, Maurizio and Guo, Gang and Mart{\'\i}nez-Pinedo, Gabriel and Mirizzi, Alessandro",
    title = "{Improved axion emissivity from a supernova via nucleon-nucleon bremsstrahlung}",
    eprint = "1906.11844",
    archivePrefix = "arXiv",
    primaryClass = "hep-ph",
    doi = "10.1088/1475-7516/2019/10/016",
    journal = "JCAP",
    volume = "10",
    number = "10",
    pages = "016",
    year = "2019",
    note = "[Erratum: JCAP 05, E01 (2020)]"
}

@article{Yu:2026xtb,
    author = "Yu, Yue and Maitra, Writasree and Dev, P. S. Bhupal and Fortin, Jean-Franccois and Harris, Steven P. and Sinha, Kuver and Zhang, Yongchao",
    title = "{Flash from the Past: New Gamma-Ray Constraints on Light CP-even Scalar from SN1987A}",
    eprint = "2603.08695",
    archivePrefix = "arXiv",
    primaryClass = "hep-ph",
    month = "3",
    year = "2026"
}

@article{Richers:2015lma,
    author = "Richers, Sherwood and Kasen, Daniel and O'Connor, Evan and Fern{\'a}ndez, Rodrigo and Ott, Christian D.",
    title = "{Monte Carlo Neutrino Transport Through Remnant Disks from Neutron Star Mergers}",
    eprint = "1507.03606",
    archivePrefix = "arXiv",
    primaryClass = "astro-ph.HE",
    doi = "10.1088/0004-637X/813/1/38",
    journal = "Astrophys. J.",
    volume = "813",
    number = "1",
    pages = "38",
    year = "2015"
}

@article{Richers:2017awc,
    author = "Richers, Sherwood and Nagakura, Hiroki and Ott, Christian D. and Dolence, Joshua and Sumiyoshi, Kohsuke and Yamada, Shoichi",
    title = "{A Detailed Comparison of Multidimensional Boltzmann Neutrino Transport Methods in Core-collapse Supernovae}",
    eprint = "1706.06187",
    archivePrefix = "arXiv",
    primaryClass = "astro-ph.HE",
    reportNumber = "YITP-17-61",
    doi = "10.3847/1538-4357/aa8bb2",
    journal = "Astrophys. J.",
    volume = "847",
    number = "2",
    pages = "133",
    year = "2017"
}

@article{Richers:2020ntq,
    author = "Richers, Sherwood",
    title = "{Rank-3 Moment Closures in General Relativistic Neutrino Transport}",
    eprint = "2009.09046",
    archivePrefix = "arXiv",
    primaryClass = "astro-ph.HE",
    doi = "10.1103/PhysRevD.102.083017",
    journal = "Phys. Rev. D",
    volume = "102",
    number = "8",
    pages = "083017",
    year = "2020"
}

@article{Krnjaic:2015mbs,
    author = "Krnjaic, Gordan",
    title = "{Probing Light Thermal Dark-Matter With a Higgs Portal Mediator}",
    eprint = "1512.04119",
    archivePrefix = "arXiv",
    primaryClass = "hep-ph",
    reportNumber = "FERMILAB-PUB-15-550-A",
    doi = "10.1103/PhysRevD.94.073009",
    journal = "Phys. Rev. D",
    volume = "94",
    number = "7",
    pages = "073009",
    year = "2016"
}

@article{Silveira:1985rk,
    author = "Silveira, Vanda and Zee, A.",
    title = "{SCALAR PHANTOMS}",
    reportNumber = "DOE-ER-40048-13 P5",
    doi = "10.1016/0370-2693(85)90624-0",
    journal = "Phys. Lett. B",
    volume = "161",
    pages = "136--140",
    year = "1985"
}

@article{Beacham:2019nyx,
    author = "Beacham, J. and others",
    title = "{Physics Beyond Colliders at CERN: Beyond the Standard Model Working Group Report}",
    eprint = "1901.09966",
    archivePrefix = "arXiv",
    primaryClass = "hep-ex",
    reportNumber = "CERN-PBC-REPORT-2018-007",
    doi = "10.1088/1361-6471/ab4cd2",
    journal = "J. Phys. G",
    volume = "47",
    number = "1",
    pages = "010501",
    year = "2020"
}

@article{Boiarska:2019jym,
    author = "Boiarska, Iryna and Bondarenko, Kyrylo and Boyarsky, Alexey and Gorkavenko, Volodymyr and Ovchynnikov, Maksym and Sokolenko, Anastasia",
    title = "{Phenomenology of GeV-scale scalar portal}",
    eprint = "1904.10447",
    archivePrefix = "arXiv",
    primaryClass = "hep-ph",
    doi = "10.1007/JHEP11(2019)162",
    journal = "JHEP",
    volume = "11",
    pages = "162",
    year = "2019"
}

@article{Boiarska:2019vid,
    author = "Boiarska, Iryna and Bondarenko, Kyrylo and Boyarsky, Alexey and Ovchynnikov, Maksym and Ruchayskiy, Oleg and Sokolenko, Anastasia",
    title = "{Light scalar production from Higgs bosons and FASER 2}",
    eprint = "1908.04635",
    archivePrefix = "arXiv",
    primaryClass = "hep-ph",
    doi = "10.1007/JHEP05(2020)049",
    journal = "JHEP",
    volume = "05",
    pages = "049",
    year = "2020"
}

@article{Sibiryakov:2020eir,
    author = "Sibiryakov, Sergey and S{\o}rensen, Philip and Yu, Tien-Tien",
    title = "{BBN constraints on universally-coupled ultralight scalar dark matter}",
    eprint = "2006.04820",
    archivePrefix = "arXiv",
    primaryClass = "hep-ph",
    reportNumber = "DESY-19-234, CERN-TH-2020-091, INR-TH-2020-001",
    doi = "10.1007/JHEP12(2020)075",
    journal = "JHEP",
    volume = "12",
    pages = "075",
    year = "2020"
}

@article{Cerdeno:2026rgq,
    author = "Cerde{\~n}o, David and Cerme{\~n}o, Marina and Mac{\'\i}as C{\'a}rdenas, Karen",
    title = "{Supernova emission of neutrinophilic dark fermions: self-consistent cooling bounds from free streaming to trapping}",
    eprint = "2612.15469",
    archivePrefix = "arXiv",
    primaryClass = "hep-ph",
    reportNumber = "IFT-UAM/CSIC-26-192",
    month = "12",
    year = "2026"
}

@article{Bauer:2017ota,
    author = "Bauer, Martin and Haisch, Ulrich and Kahlhoefer, Felix",
    title = "{Simplified dark matter models with two Higgs doublets: I. Pseudoscalar mediators}",
    eprint = "1701.07427",
    archivePrefix = "arXiv",
    primaryClass = "hep-ph",
    reportNumber = "CERN-TH-2017-011, DESY-17-010",
    doi = "10.1007/JHEP05(2017)138",
    journal = "JHEP",
    volume = "05",
    pages = "138",
    year = "2017"
}

@article{Bauer:2017ris,
    author = "Bauer, Martin and Neubert, Matthias and Thamm, Andrea",
    title = "{Collider Probes of Axion-Like Particles}",
    eprint = "1708.00443",
    archivePrefix = "arXiv",
    primaryClass = "hep-ph",
    reportNumber = "MITP-17-047",
    doi = "10.1007/JHEP12(2017)044",
    journal = "JHEP",
    volume = "12",
    pages = "044",
    year = "2017"
}

@article{Curtin:2013fra,
    author = "Curtin, David and others",
    title = "{Exotic decays of the 125 GeV Higgs boson}",
    eprint = "1312.4992",
    archivePrefix = "arXiv",
    primaryClass = "hep-ph",
    reportNumber = "YITP-13-47, PITT-PACC-1314",
    doi = "10.1103/PhysRevD.90.075004",
    journal = "Phys. Rev. D",
    volume = "90",
    number = "7",
    pages = "075004",
    year = "2014"
}

@article{Lella:2023bfb,
    author = "Lella, Alessandro and Carenza, Pierluca and Co', Giampaolo and Lucente, Giuseppe and Giannotti, Maurizio and Mirizzi, Alessandro and Rauscher, Thomas",
    title = "{Getting the most on supernova axions}",
    eprint = "2306.01048",
    archivePrefix = "arXiv",
    primaryClass = "hep-ph",
    doi = "10.1103/PhysRevD.109.023001",
    journal = "Phys. Rev. D",
    volume = "109",
    number = "2",
    pages = "023001",
    year = "2024"
}

@article{Cox:2024oeb,
    author = "Cox, Peter and Dolan, Matthew J. and Hiskens, Frederick J.",
    title = "{Photonic freeze-in}",
    eprint = "2412.17308",
    archivePrefix = "arXiv",
    primaryClass = "hep-ph",
    doi = "10.1103/4w66-9tqz",
    journal = "Phys. Rev. D",
    volume = "113",
    number = "11",
    pages = "115031",
    year = "2026"
}

@article{Stadnik:2015kia,
    author = "Stadnik, Y. V. and Flambaum, V. V.",
    title = "{Can dark matter induce cosmological evolution of the fundamental constants of Nature?}",
    eprint = "1503.08540",
    archivePrefix = "arXiv",
    primaryClass = "astro-ph.CO",
    doi = "10.1103/PhysRevLett.115.201301",
    journal = "Phys. Rev. Lett.",
    volume = "115",
    number = "20",
    pages = "201301",
    year = "2015"
}

@article{Stadnik:2020bfk,
    author = "Stadnik, Yevgeny V.",
    title = "{New bounds on macroscopic scalar-field topological defects from non-transient signatures due to environmental dependence and spatial variations of the fundamental constants}",
    eprint = "2006.00185",
    archivePrefix = "arXiv",
    primaryClass = "hep-ph",
    doi = "10.1103/PhysRevD.102.115016",
    journal = "Phys. Rev. D",
    volume = "102",
    pages = "115016",
    year = "2020"
}

@article{Bauer:2022rwf,
    author = "Bauer, Martin and Rostagni, Guillaume and Spinner, Jonas",
    title = "{Axion-Higgs portal}",
    eprint = "2207.05762",
    archivePrefix = "arXiv",
    primaryClass = "hep-ph",
    reportNumber = "IPPP/22/45, TTP22-043",
    doi = "10.1103/PhysRevD.107.015007",
    journal = "Phys. Rev. D",
    volume = "107",
    number = "1",
    pages = "015007",
    year = "2023"
}

@article{Gori:2026dfk,
    author = "Gori, Stefania",
    title = "{Axions and ALPs beyond the QCD axion}",
    eprint = "2612.12731",
    archivePrefix = "arXiv",
    primaryClass = "hep-ph",
    month = "12",
    year = "2026"
}

@article{Qi:2025qsj,
    author = "Qi, Xueying and Song, Huayang and Su, Wei",
    title = "{Complete light long-lived particles searches in Type-I 2HDM}",
    eprint = "2508.12309",
    archivePrefix = "arXiv",
    primaryClass = "hep-ph",
    doi = "10.1007/JHEP03(2026)259",
    journal = "JHEP",
    volume = "03",
    pages = "259",
    year = "2026"
}

@article{Ala-Mattinen:2023rbm,
    author = "Ala-Mattinen, Kalle and Heikinheimo, Matti and Tuominen, Kimmo and Kainulainen, Kimmo",
    title = "{Anatomy of real intermediate state-subtraction scheme}",
    eprint = "2309.16615",
    archivePrefix = "arXiv",
    primaryClass = "hep-ph",
    reportNumber = "HIP-2023-14/TH",
    doi = "10.1103/PhysRevD.108.096034",
    journal = "Phys. Rev. D",
    volume = "108",
    number = "9",
    pages = "096034",
    year = "2023"
}

@article{Bedaque:2018wns,
    author = "Bedaque, Paulo F. and Reddy, Sanjay and Sen, Srimoyee and Warrington, Neill C.",
    title = "{Neutrino-nucleon scattering in the neutrino-sphere}",
    eprint = "1801.07077",
    archivePrefix = "arXiv",
    primaryClass = "nucl-th",
    reportNumber = "INT-PUB-18-003",
    doi = "10.1103/PhysRevC.98.015802",
    journal = "Phys. Rev. C",
    volume = "98",
    number = "1",
    pages = "015802",
    year = "2018"
}

@article{Fiorillo:2024upk,
    author = "Fiorillo, Damiano F. G. and Vitagliano, Edoardo",
    title = "{Self-Interacting Dark Sectors in Supernovae Can Behave as a Relativistic Fluid}",
    eprint = "2404.07714",
    archivePrefix = "arXiv",
    primaryClass = "hep-ph",
    doi = "10.1103/PhysRevLett.133.251004",
    journal = "Phys. Rev. Lett.",
    volume = "133",
    number = "25",
    pages = "251004",
    year = "2024"
}

@article{Krause:2016xku,
    author = "Krause, Marcel and Muhlleitner, Margarete and Santos, Rui and Ziesche, Hanna",
    title = "{Higgs-to-Higgs boson decays in a 2HDM at next-to-leading order}",
    eprint = "1609.04185",
    archivePrefix = "arXiv",
    primaryClass = "hep-ph",
    doi = "10.1103/PhysRevD.95.075019",
    journal = "Phys. Rev. D",
    volume = "95",
    number = "7",
    pages = "075019",
    year = "2017"
}

@article{Fearing:1999fw,
    author = "Fearing, H. W. and Scherer, S.",
    title = "{Field transformations and simple models illustrating the impossibility of measuring off-shell effects}",
    eprint = "nucl-th/9909076",
    archivePrefix = "arXiv",
    reportNumber = "TRI-PP-99-30A, MKPH-T-99-21",
    doi = "10.1103/PhysRevC.62.034003",
    journal = "Phys. Rev. C",
    volume = "62",
    pages = "034003",
    year = "2000"
}

@article{Virtanen:2019joe,
    author = "Virtanen, Pauli and others",
    title = "{SciPy 1.0--Fundamental Algorithms for Scientific Computing in Python}",
    eprint = "1907.10121",
    archivePrefix = "arXiv",
    primaryClass = "cs.MS",
    doi = "10.1038/s41592-019-0686-2",
    journal = "Nature Meth.",
    volume = "17",
    pages = "261",
    year = "2020"
}

@article{Sobol:1967,
    author = "Sobol', I. M.",
    title = "{On the distribution of points in a cube and the approximate evaluation of integrals}",
    doi = "10.1016/0041-5553(67)90144-9",
    journal = "USSR Comput. Math. Math. Phys.",
    volume = "7",
    number = "4",
    pages = "86--112",
    year = "1967"
}

@article{Feautrier:1964,
    author = "Feautrier, Paul",
    title = "{Sur la r{\'e}solution num{\'e}rique de l'{\'e}quation de transfert}",
    journal = "C. R. Acad. Sci. Paris",
    volume = "258",
    pages = "3189",
    year = "1964"
}

@article{Schinder:1989,
    author = "Schinder, Paul J. and Bludman, Sidney A.",
    title = "{Radiative transport in spherical static spacetime: General relativistic tangent-ray method for the variable Eddington factors}",
    doi = "10.1086/168015",
    journal = "Astrophys. J.",
    volume = "346",
    pages = "350",
    year = "1989"
}

@article{Anderson:1965,
    author = "Anderson, Donald G.",
    title = "{Iterative Procedures for Nonlinear Integral Equations}",
    doi = "10.1145/321296.321305",
    journal = "J. ACM",
    volume = "12",
    number = "4",
    pages = "547--560",
    year = "1965"
}

\end{document}